\documentclass[12pt]{article}
\usepackage[utf8]{inputenc}
\usepackage[margin=1in]{geometry}
\usepackage{amsmath}
\usepackage{booktabs}
\usepackage{threeparttable}
\usepackage{float}
\usepackage{graphicx}
\usepackage{amsmath, amsthm, amssymb}
\newtheorem{assumption}{Assumption}
\newtheorem{proposition}{Proposition}
\newtheorem{lemma}{Lemma}
\newtheorem{theorem}{Theorem}
\newtheorem{remark}{Remark}
\newtheorem{definition}{Definition}
\newtheorem{corollary}{Corollary}

\usepackage{amssymb}
\usepackage{amsfonts}
\usepackage{geometry}
\usepackage{hyperref}
\usepackage{algorithm}
\usepackage{algpseudocode}
\usepackage{color}
\usepackage{mathtools}
\usepackage{ragged2e}
\usepackage{setspace}
\usepackage{booktabs}
\usepackage{float}
\usepackage{amsthm}
\numberwithin{equation}{section}
\usepackage[nameinlink]{cleveref}
\usepackage{hyperref}
\usepackage{enumitem}

\usepackage{soul}

\hypersetup{colorlinks=true,
citecolor = blue,
linkcolor = blue
}
\usepackage[page]{appendix} 
 \usepackage[
backend=biber,
uniquename=false,
style=authoryear-comp,
natbib=true,
 maxcitenames=2
]{biblatex}
\usepackage{longtable}
\title{Nonparametric Test for the Equality of Conditional Distributions in Selection Models 
}
\author{Vitória Wendt¹ Cristine Pinto¹ Luís Alvarez²\vspace{.2em}\\\textit{¹ Insper Institute of Education and Research \vspace{.1em}}\\\textit{² University of Sao Paulo\vspace{.1em}}}
\begin{document}
\onehalfspacing
\maketitle
\begin{abstract}
Selection models are very popular in economics. In many settings, selection is visible through an irregularity or discontinuity in the support of some random variable. In this sense, we can detect selection by testing equality of distributions across different points (or regions) of the variable's support. With this in mind, this paper develops a nonparametric framework for testing equality of conditional distributions in selection models. The proposed hypothesis is fully distributional and covers implications of exogeneity, continuity and model validation as special cases. The method is based on the Maximum Mean Discrepancy (MMD) test statistic.
We show that existing MMD-based tests are invalid under irregular selection mechanisms, leading to size and power distortions. This is because they rely on strict assumptions, such as overlap and smoothness of the conditional distribution, that usually fail under irregular selection. To address this, we replace these assumptions and introduce a new estimation procedure that ensures valid asymptotic inference. We show that these modifications restore the asymptotic behavior of the test, and we prove that our test procedure has power against local alternatives that converge to the null more slowly than $t_n^{-1/2}$, where $t_n$ is the effective sample size. Simulation results confirm good size and power properties in finite samples.
\vspace{1em}

\end{abstract}

\newpage


\justifying

\section{Introduction}
\label{sec:introduction}

Many assumptions required in empirical works override statements about the selection rule and, in many cases, this selection appears as some kind of irregularity (discontinuity) in the conditioning variable support. Exogeneity of a
treatment with bunching requires that units at the mass point and units around it do not differ in their unobservables
\citep{https://doi.org/10.3982/ECTA11231, CaetanoCaetanoNielsen2024}. In regression discontinuity designs, the vector of
characteristics (covariates) should not jump at the cutoff \citep{LEE2008675}.
A correctly specified propensity score balances the covariates of
treated and control units \citep{cfd0d094-a3bb-324f-81c5-0f0ea00d6ecf}.
 Validation of a structural model requires that the distribution of the
data simulated from the model must be equal to the observed data distribution, preferably out-of-sample \citep{10.1257/aer.96.5.1384}. In practice, these assumptions are
assessed through conditional means: a discontinuity in the conditional
mean at the bunching point, standardized mean differences after matching,
or $t$-tests on covariates at the cutoff. Mean-based checks are
convenient, but the restrictions they assess are distributional. A
selection mechanism that changes the dispersion, the tails, or the shape
of the outcome while leaving its conditional mean unchanged violates the
identifying assumption and passes every mean-based check.

A natural alternative compares whole distributions with the Maximum Mean
Discrepancy (MMD) \citep{JMLR:v13:gretton12a}, which has a conditional
version based on kernel weights in the covariates
\citep{yan2025distancekernelbasedmeasuresglobal}. The difficulty is that,
in some of the applications above, selection is irregular exactly at the point
where the comparison is made. At the cutoff of a regression
discontinuity design, each group is observed on only one side. At a
bunching point, one group sits at a mass point while the other only
approaches it. Existing conditional distributional tests maintain that
the two groups share a common conditioning variable support and that the observed
conditional law is smooth around the evaluation point, and both
conditions fail by construction at such points. We show that the
failure is not only formal: a symmetric kernel leaves a boundary bias of
order $h$, which undersmoothing does not remove, and the scaled
statistic diverges under the null along admissible bandwidth sequences.

This paper develops a nonparametric test of the equality of conditional
distributions in selection models that remains valid at points where
selection is irregular, such as the cutoff of a regression discontinuity
design or the mass point of a bunching design.
The null hypothesis compares the conditional distribution of a random
vector $Y$ given conditioning variables $U$ across two
samples at a point $u$. Depending on the application,
$Y$ is an outcome, a vector of predetermined covariates, or data
simulated from a model, and $U$ includes the variable that determines
the regime. It
covers tests of exogeneity, covariate balance, continuity at a cutoff,
and validation of simulated models as special cases. Both sides of the null are identified under a condition we
call overlap in the limit, which requires only that each regime is
observed arbitrarily close to $u$, not at $u$ itself.

The paper makes three contributions. First, we replace the standard
conditions with overlap in the limit and with smoothness of each
regime's conditional law within its own support, one-sided at a
boundary and only in the non-selection directions (X) at a mass point.
Second, we propose an estimator of the local conditional MMD with
regime-specific, boundary-corrected weights, implemented as the
equivalent kernel of a local polynomial regression within each regime.
The same formula applies at interior points, at boundaries, and at mass
points, and it coincides with the standard estimator when selection is
regular. Third, we show that the estimator is consistent, that the
scaled statistic converges under the null to a weighted sum of centered
chi-squared variables, as in the regular case, and that it is
asymptotically normal under fixed alternatives. The test is consistent,
and its power tends to one against local alternatives that converge to
the null more slowly than $t_n^{-1/2}$, where $t_n$ is the effective
sample size. The key step in the proofs is to condition on the regime
before the Taylor expansion, so that every bias term is of order
$h^{\nu+1}$ and the standard arguments for degenerate U-statistics
\citep{Lee1990} apply within each regime.

Simulations illustrate both sides of the argument. In a bunching design
where the endogeneity operates only through the variance, a mean-based
test has no power by construction, while our test detects the violation
and controls size. On the other hand, the standard conditional MMD test \citep{yan2025distancekernelbasedmeasuresglobal} over-rejects due to the symmetric kernel estimation procedure. In a regression
discontinuity design where only the skewness of a covariate jumps at the
cutoff, our test controls size, while
the standard test fails in opposite directions depending on its critical
value. In a regular propensity score design, both tests are valid. Finally, we revisit the exogeneity of television
viewing for children's skills \citep{CaetanoCaetanoNielsen2024} with
data from the PSID Child Development Supplement. We are able to test the joint
distribution of cognitive and non-cognitive skills at zero viewing conditional on income and age. We show the calculated p-values for every quantile of the conditioning variables.

Our work relates to two literatures. The first develops kernel two-sample
and conditional distributional tests
\citep{JMLR:v13:gretton12a, yan2025distancekernelbasedmeasuresglobal}.
We extend the local theory of the latter to irregular selection. The
second develops distributional exogeneity, specification and continuity tests for particular
designs. \citet{https://doi.org/10.3982/ECTA11231} tests the exogeneity
of a treatment with bunching by comparing the conditional mean of the
outcome at the mass point with its limit as the treatment approaches it.
We test the same implication for the whole conditional distribution, so
our test also detects endogeneity that leaves the conditional mean
unchanged but alters the dispersion, the tails, or the shape of the
outcome. \citet{10.1093/restud/rdx062} test the continuity of the
distribution of covariates at the cutoff of a regression discontinuity
design using the observations closest to it. Our test allows the
outcome to be multivariate, so the covariates are tested jointly.
\citet{bugni2026dominance} test a stochastic dominance restriction
between the distributions on the two sides of the cutoff. We test the
equality of the two distributions directly, so our test also detects
departures that are consistent with an ordering.
\citet{santanna2023specificationtestsgeneralizedpropensity} test whether
a parametric model for the propensity score is correctly specified. Our
test addresses a different question: it does not assume a parametric
model for the score, and tests the balancing property itself, the
equality of the conditional distribution of the covariates across
treated and control units at a given value of the score. Our framework
treats these designs within a single local test.
Aggregating it over the covariate space is left for future work.

The remainder of the paper is organized as follows.
Section~\ref{sec2} presents the model and testing
framework. Section~\ref{sec3} introduces the
conditional MMD statistic. Section~\ref{sec4}
develops the estimator. Section~\ref{sec5}
establishes the asymptotic theory. Section~\ref{sec6}
studies power under local alternatives.
Section~\ref{sec7} presents simulation evidence.
Section~\ref{sec8} reports the empirical application, and
Section~\ref{sec:conclusion} concludes.

\section{Setup and   Testing Framework}\label{sec2}
We consider one or two populations indexed by $l \in \{1,2\}$.
For each unit $i$ in population $l$, let $Y_i^{(l)} \in \mathbb{R}^q$ be
an outcome, let $X_i^{(l)} \in \mathbb{R}^p$ and
$Z_i^{(l)} \in \mathbb{R}$ be covariates, write
$U_i^{(l)} = (X_i^{(l)}, Z_i^{(l)})$, and let $D_i^{(l)} \in \{0,1\}$
be a regime indicator determined by $Z_i^{(l)}$ through a (possibly
stochastic) selection rule $D_i^{(l)} = g(Z_i^{(l)}, V_i^{(l)})$, where
$V_i^{(l)}$ is unobserved. The observed sample is
$\{(Y_i^{(l)}, U_i^{(l)}, D_i^{(l)})\}_{i=1}^{n_l}$.

\begin{assumption}[Data Generating Process]
\label{Ass1}
For $l = 1,2$, the vectors $\{(Y_i^{(l)}, U_i^{(l)}, D_i^{(l)})\}_{i=1}^{n_l}$
are i.i.d.\ draws from a distribution $P^{(l)}$, and the samples from
the two populations are independent of each other.
\end{assumption}

The leading example motivating our framework is the separable selection
model,
\[
  Y_i^{(l)} = \mu^{(l)}(U_i^{(l)}, D_i^{(l)}) + \varepsilon_i^{(l)},
  \qquad
  D_i^{(l)} = g(Z_i^{(l)}, V_i^{(l)}),
\]
where $\mu^{(l)}$ is an unknown structural function and
$\varepsilon_i^{(l)}$ is an unobserved disturbance. The sharp case
$D_i^{(l)} = \mathbf{1}\{Z_i^{(l)} \ge z_0\}$ is included. We place no
restriction on the dependence between $\varepsilon_i^{(l)}$ and
$V_i^{(l)}$, so selection into a regime may depend on the
disturbance. Testing an implication of the absence
of such dependence is one of the main uses of our test
(Example~\ref{ex:exogeneity}), so it cannot be imposed as part of the
model. 

The selection model describes why the conditional law of the outcome may
differ across regimes or populations, but the test does not require
estimating it. The test uses only the conditional distributions of the observed
outcome within each regime, $P^{(l)}_{Y \mid U=u, D=d}$, which are
features of the observed data whatever the selection rule. A difference
between these distributions may reflect, for instance, selection on
unobservables or a gap between observed and simulated data, as in
model validation. The only restriction that selection places on the
comparison concerns support, $P^{(l)}_{Y \mid U=u, D=d}$ is informative
only at points that regime $d$ reaches in population $l$, exactly or in
the limit.

The object of interest is the conditional law of the outcome in regime
$d$, $P^{(l)}_{Y \mid U=u, D=d}$, which by Assumption~\ref{Ass1} equals
$P^{(l)}_{Y(d) \mid U=u, D=d}$, the law of the potential outcome under
regime $d$ among units in that regime. Our goal is to compare
$P^{(l)}_{Y \mid U=u, D=d}$ with $P^{(l')}_{Y \mid U=u, D=d'}$ for two
regime--population pairs $(l,d)$ and $(l',d')$ at an evaluation point
$u \in \mathbb{R}^{p+1}$, chosen independently of the outcome data.
Because each unit is observed under only one regime,
$P^{(l)}_{Y \mid U=u, D=d}$ is informative only at points that regime $d$
reaches in population $l$, exactly or in the limit.

\begin{assumption}[Overlap in the limit]\label{Ass:overlap}
For the comparison $(l,d)$ versus $(l',d')$ at $u$,
$P^{(l)}(D^{(l)} = d) > 0$, $P^{(l')}(D^{(l')} = d') > 0$, and for
every $\eta > 0$,
\[
    P^{(l)}\bigl(\|U^{(l)} - u\| < \eta \,\big|\, D^{(l)} = d\bigr) > 0
    \quad\text{and}\quad
    P^{(l')}\bigl(\|U^{(l')} - u\| < \eta \,\big|\, D^{(l')} = d'\bigr) > 0,
\]
where $\|\cdot\|$ is the Euclidean norm. Moreover, $v \mapsto P^{(l)}_{Y \mid U=v, D=d}$ and
$v \mapsto P^{(l')}_{Y \mid U=v, D=d'}$ are weakly continuous in a neighborhood of $u$. 
\end{assumption}

Under Assumptions~\ref{Ass1} and~\ref{Ass:overlap}, the object of
interest is identified at $u$ as a local limit of the observed outcome
distribution,

\begin{equation}
\label{def_eq}
        P^{(l)}_{Y \mid U=u, D=d}
    =
   \lim_{\eta \downarrow 0}\,
   P^{(l)}\bigl(Y^{(l)} \,\big|\, \|U^{(l)} - u\| < \eta,\ D^{(l)} = d\bigr),
\end{equation}
in the sense of weak convergence, and analogously for $(l',d')$.

\begin{remark}\label{rem:interior}
Assumption~\ref{Ass:overlap} does not require either regime to
operate at $u$ itself, only arbitrarily close to it. The classical
overlap condition is the special case in which $u$ lies in the
interior of both conditional supports,  in which case the conditional distribution at point $u$ is well-defined and coincides with the limit in \eqref{def_eq}. At boundary points, as at the cutoff of a
regression discontinuity design, only the limit is available.
\end{remark}

Our testing framework is built on this object. For a comparison
$(l,d)$ versus $(l',d')$, with $(l,d) \neq (l',d')$, at a point $u$
satisfying Assumption~\ref{Ass:overlap}, we consider
\begin{equation}
\label{eq:hypothesis_local}
H_0 : P^{(l)}_{Y \mid U=u, D=d} = P^{(l')}_{Y \mid U=u, D=d'}
\quad \text{versus} \quad
H_a : P^{(l)}_{Y \mid U=u, D=d} \neq P^{(l')}_{Y \mid U=u, D=d'}.
\end{equation}
Both sides of $H_0$ are identified from the observed data, so the
hypothesis is empirically refutable.

Our framework is general and encompasses several empirical cases, such as exogeneity, propensity score balancing, continuity, and validation of simulated models.

\medskip
\refstepcounter{example}\label{ex:exogeneity}
\noindent\textbf{Example \theexample}: \textit{Exogeneity of the assignment
mechanism in models with bunching} ($l=l'$, $d \neq d'$). Fixing the
population and allowing regimes to differ, $H_0$ asserts that
$P^{(l)}_{Y \mid U=u, D=0} = P^{(l)}_{Y \mid U=u, D=1}$. Consider the
separable model $Y^{(l)} = \mu^{(l)}(U^{(l)}) + \varepsilon^{(l)}$, where
the structural function $\mu^{(l)}$ is common to both regimes and
continuous at $u$, as in \citet{https://doi.org/10.3982/ECTA11231}. Then, at $u$, the
conditional laws of $Y^{(l)}$ in the two regimes are the conditional laws
of $\varepsilon^{(l)}$ shifted by the same constant $\mu^{(l)}(u)$, and
$H_0$ is equivalent to
$P(\varepsilon^{(l)} \mid U^{(l)}=u, D^{(l)}=0)
= P(\varepsilon^{(l)} \mid U^{(l)}=u, D^{(l)}=1)$. Since $D^{(l)}$ is
binary, this is the distributional exogeneity condition
$\varepsilon^{(l)} \perp D^{(l)} \mid U^{(l)}=u$, which extends the
mean-level condition of \citet{https://doi.org/10.3982/ECTA11231} to the full conditional
distribution. In this setting, one regime sits at the bunching point
$u = (x, z_0)$ while the other only approaches it as
$Z^{(l)} \downarrow z_0$, so the standard overlap condition fails but
Assumption~\ref{Ass:overlap} holds.

\medskip
\textbf{Example 2}: \textit{Balance in Propensity Score Matching}
($l=l'$, $d \neq d'$). Fixing the population and setting $U = e(X)$
equal to the propensity score, $H_0$ asserts that the conditional
distribution of the pre-treatment covariates $Y = X$ given the
propensity score coincides across treated and control units,
$P^{(l)}_{Y \mid U=u, D=0} = P^{(l)}_{Y \mid U=u, D=1}$. This is the
distributional balancing property underlying propensity score methods:
by the theorem of \citet{cfd0d094-a3bb-324f-81c5-0f0ea00d6ecf}, if
$e(\cdot)$ is correctly specified, then $X$ and $D$ are independent
conditional on $e(X)$, so treated and control units sharing the same
value of $U$ are exchangeable in their covariate distribution. A rejection of $H_0$ is a direct diagnostic of misspecification of
$e(\cdot)$, matching or weighting on $U$ leaves systematic covariate
differences between the groups.

\medskip
\textbf{Example 3}: \textit{Continuity in Regression Discontinuity}
($l=l'$, $d \neq d'$). Fixing the population and setting $U=Z$ equal
to the running variable, with $D=\mathbf{1}\{Z\geq z_0\}$ and $Y$ a
vector of predetermined covariates, $H_0$ asserts that the conditional
distribution of $Y$ given $Z$ coincides on either side of the cutoff,
$P^{(l)}_{Y \mid U=z_0, D=0} = P^{(l)}_{Y \mid U=z_0, D=1}$, where each
side is obtained as a one-sided limit as $Z \to z_0$. This is the
standard falsification check of the RDD design
\citep{LEE2008675,IMBENS2008615}: because $Y$ is predetermined, any
discontinuity in its distribution at $z_0$ reveals that units are not
smoothly distributed across the cutoff, for instance through
manipulation or sorting on the running variable, which threatens the
as-good-as-random assignment that identifies the treatment effect. Since each regime is observed only on one side of $z_0$,
the example lies outside classical overlap but within
Assumption~\ref{Ass:overlap}.

\medskip
\textbf{Example 4}: \textit{Validation of a simulated model}
($d = d'$, $l \neq l'$). Let population 1 be the observed data and
population 2 a sample simulated from a structural model, for instance
a calibrated or estimated model of $Y$ given $(U, D)$. Fixing the
regime and comparing the two, $H_0$ asserts that, at $u$, the model
reproduces the conditional distribution of the observed outcome under
regime $d$, $P^{(1)}_{Y \mid U=u, D=d} = P^{(2)}_{Y \mid U=u, D=d}$.
Unlike validation based on matching a few moments, the test compares
the full conditional distribution, so it detects models that fit the
mean but miss the dispersion, tails, or shape of the outcome. A
rejection indicates that the simulated model does not reproduce the
data at $u$ under regime $d$. The comparison requires $u$ to be
reached by regime $d$ in both the observed and the simulated data.


\section{Local Test Statistic}\label{sec3}
Let $\mathcal{Y} \subseteq \mathbb{R}^q$ denote the outcome space, and
let $\mathcal{H}_k$ be the reproducing kernel Hilbert space associated
with a bounded, continuous, and characteristic kernel
$k: \mathcal{Y} \times \mathcal{Y} \to \mathbb{R}$. 

Let $\Pi_k(P) := \int k(y,\cdot)\, dP(y)$ denote the kernel mean
embedding of a distribution $P$ on $\mathcal{Y}$, and write
\[
    \psi^{(l)}_d(u) := \Pi_k\bigl(P^{(l)}_{Y \mid U=u, D=d}\bigr)
    \in \mathcal{H}_k
\]
for the embedding of the conditional outcome distribution of regime
$d$ in population $l$ at $u$. For a comparison $(l,d)$ versus
$(l',d')$ at a point $u$ satisfying Assumption~\ref{Ass:overlap},
define the local conditional MMD
\[
    \gamma^2_k(u)
    :=
    \bigl\| \psi^{(l)}_d(u) - \psi^{(l')}_{d'}(u) \bigr\|^2_{\mathcal{H}_k}
    = m^{(l)}_d(u) + m^{(l')}_{d'}(u) - 2\, m^{(l,l')}_{d d'}(u),
\]
where
\[
    m^{(l)}_d(u) := \bigl\|\psi^{(l)}_d(u)\bigr\|^2_{\mathcal{H}_k}
    = \int\!\!\int k(y,y')\, dP^{(l)}_{Y \mid U=u, D=d}(y)\,
      dP^{(l)}_{Y \mid U=u, D=d}(y'),
\]
and
\[
    m^{(l,l')}_{d d'}(u)
    := \bigl\langle \psi^{(l)}_d(u),\, \psi^{(l')}_{d'}(u)
       \bigr\rangle_{\mathcal{H}_k}
    = \int\!\!\int k(y,y')\, dP^{(l)}_{Y \mid U=u, D=d}(y)\,
      dP^{(l')}_{Y \mid U=u, D=d'}(y').
\]
The cross term is an inner product of the two embeddings and
therefore requires no joint conditioning of the two populations at a
common covariate value. Since $k$ is characteristic,
$\gamma^2_k(u) = 0$ if and only if $H_0$ in
\eqref{eq:hypothesis_local} holds.

Because $k$ is bounded and continuous, the weak continuity in
Assumption~\ref{Ass:overlap} implies that $v \mapsto \psi^{(l)}_d(v)$
is continuous in $\mathcal{H}_k$ near $u$. Each term of $\gamma^2_k(u)$
is therefore identified as the limit of the corresponding term
computed on the units of regime $d$ with $\|U^{(l)} - u\| <
\varepsilon$, as $\varepsilon \downarrow 0$. At interior points this
limit is two-sided; at boundary points, such as the cutoff of a
regression discontinuity design, it is one-sided, since regime $d$ is
observed on only one side of $u$. The same object and the same
decomposition apply in both cases.

\begin{corollary}\label{col1}
Let $k$ be a bounded, continuous, and characteristic kernel on
$\mathcal{Y}$, and let Assumptions~\ref{Ass1}
and~\ref{Ass:overlap} hold at $u$. Then $\gamma^2_k(u) = 0$ if and
only if $H_0$ in \eqref{eq:hypothesis_local} holds.
\end{corollary}


\section{Estimation}\label{sec4}

We present a single estimator of the local conditional MMD
$\gamma^2_k(u)$ of Section~\ref{sec3}, valid at the evaluation point
$u$ whether it is interior to the support of each regime or lies on
its boundary. The estimator \eqref{eq:cmmd_estimator} has the same
three-term U-statistic structure in both cases; what varies is not the
estimator but the kernel weight \eqref{eq:product_kernel} that enters
it. The weight has two ingredients. First, it is regime-specific: the
indicator $\mathbf{1}\{D_i^{(l)}=d\}$ restricts estimation of each
component to observations in the relevant regime. Second, within that
regime it uses the ordinary symmetric kernel when regime $d$ is
observed on both sides of $u$, a one-sided, boundary-corrected kernel
in the $Z$ direction when regime $d$ is observed on only one side, and
no smoothing in $Z$ when regime $d$ sits on a mass point at $u$. The
switch is encoded in the definition of $K_{u,d}$ in
\eqref{eq:boundary_weights} and requires no separate estimator. In
all cases the bias is of order $O(h^{\nu+1})$ (Section~\ref{sec5}).
When $u$ is interior for both regimes, the estimator coincides with
that of a standard kernel-based conditional MMD test.

\subsection{Kernel Weights}

Following the multivariate kernel framework of \citet{li2006}, let
$U = (X, Z) \in \mathbb{R}^{p+1}$ and let $u = (x,z)$ be the
evaluation point. The local geometry of each regime at $u$ is
restricted as follows.

\begin{assumption}[Boundary geometry]\label{Ass:geometry}
For each regime $(l,d)$ entering the comparison, there is a
neighbourhood $N$ of $u$ such that the support of $U^{(l)}$ given
$D^{(l)}=d$, intersected with $N$, is one of the following:
$N$ itself (\emph{interior case});
$\{(x',z') \in N : z' \ge z\}$ or $\{(x',z') \in N : z' \le z\}$
(\emph{boundary case in $Z$}); or
$\{(x',z') \in N : z' = z\}$ (\emph{degenerate case in $Z$}). We
write $N^{(l)}_d(u)$ for this set, and let $q_{u,d}:= p+1$ in the
interior and boundary cases and $q_{u,d}:= p$ in the degenerate case.
\end{assumption}

Assumption~\ref{Ass:geometry} confines any irregularity of the
regime's support near $u$ to the $Z$ direction, which governs
selection: in the $X$ directions every regime is observed on both
sides of $x$. It covers every point at which classical overlap holds.
It also covers the cutoff of a regression discontinuity design, where each regime
occupies one side of $z_0$, and the mass point of a bunching design,
where one regime places all its mass at $Z = z$ (degenerate case) and
the other approaches $z$ from one side (boundary case). The integer
$q_{u,d}$ is the number of directions in which the regime-$d$ component
is smoothed: in the degenerate case, every observation of the regime
has $Z_i^{(l)} = z$, so no smoothing in $Z$ is needed.
\begin{assumption}[Interior kernel order]\label{Ass3}
The univariate smoothing kernel $g$ is of order $\nu \geq 1$:
\[
    \int g(t)\,dt = 1, \qquad
    \int t^{r} g(t)\,dt = 0
    \;\;\text{for}\;\; r = 1, \dots, \nu, \qquad
    \int t^{\nu+1} g(t)\,dt \neq 0,
\]
and $g$ is bounded with $\int g(t)^2\,dt < \infty$ and
$\int |t|^{\nu+1}\,|g(t)|\,dt < \infty$.
\end{assumption}

We index the kernel by the number $\nu$ of vanishing moments, so that
the leading bias term is of order $h^{\nu+1}$. In the convention of
\citet{li2006}, which counts the order of the first
non-vanishing moment, $g$ is a kernel of order $\nu+1$; a symmetric
second-order kernel, such as the Gaussian, corresponds to $\nu = 1$.

In the boundary case of Assumption~\ref{Ass:geometry}, regime $d$ is
observed on only one side of $z$, and a symmetric kernel integrated
over a half-line has a nonzero first moment. The kernel in the $Z$
direction is therefore replaced by a one-sided kernel with the same
moment properties on the half-line.

\begin{assumption}[Boundary-corrected kernel in $Z$]\label{Ass:bk}
In the boundary case of Assumption~\ref{Ass:geometry}, let
$[0,\infty)$ denote the side of $z$ on which regime $d$ is observed,
after a sign change if necessary. The one-sided kernel $g^{b}_{u,d}$ is
supported on $[0,\infty)$, bounded, square-integrable, and of order
$\nu$:
\[
    \int_0^{\infty} g^{b}_{u,d}(t)\,dt = 1,
    \qquad
    \int_0^{\infty} t^{r}\, g^{b}_{u,d}(t)\,dt = 0
    \;\;\text{for}\;\; r = 1, \dots, \nu,
    \qquad
    \int_0^{\infty} t^{\nu+1}\, g^{b}_{u,d}(t)\,dt \neq 0,
\]
and $\int_0^{\infty} |t|^{\nu+1}\,\bigl|g^{b}_{u,d}(t)\bigr|\,dt < \infty$.
\end{assumption}

The kernel used for regime $d$ at $u$ is
\begin{equation}\label{eq:boundary_weights}
    K_{u,d}(t_X, t_Z)
    =
    \left(\prod_{s=1}^{p} g(t_{X,s})\right)
    \times
    g^{b}_{u,d}(t_Z),
\end{equation}
where $g^{b}_{u,d}$ is the one-sided kernel of
Assumption~\ref{Ass:bk} in the boundary case, and
$g^{b}_{u,d}(t_Z) = \mathbf{1}\{t_Z = 0\}$ in the degenerate case, so
that only observations with $Z_i^{(l)} = z$ receive weight and there is
no smoothing in $Z$. 

The regime-specific weight is then
\begin{equation}\label{eq:product_kernel}
    G^{(l)}_{d}\bigl(U_i^{(l)} - u\bigr)
    =
    \frac{1}{(h^{(l)}_{d})^{q_{u,d}}}\,
    K_{u,d}\!\left(
        \frac{X_i^{(l)} - x}{h^{(l)}_{d}},\,
        \frac{Z_i^{(l)} - z}{h^{(l)}_{d}}
    \right)
    \mathbf{1}\bigl\{D_i^{(l)} = d\bigr\},
\end{equation}
which weights observations of regime $d$ with covariates close to
$u$, with moments in the $Z$ direction corrected for the one-sided
truncation of the regime's support when $u$ lies on its boundary.

Both features of \eqref{eq:product_kernel} are needed. The indicator
ensures that the regime-$d$ component uses only observations from
that regime; in a regression discontinuity design, only observations
on the correct side of the cutoff, and in a bunching design, for the
regime observed off the mass point, only observations with $Z$ away
from it. Without it, the estimator mixes regimes and does not target a
regime-specific object. The boundary correction ensures that, at
boundary points, the moments of the weight in the $Z$ direction vanish
up to order $\nu$. Without it, side selection alone leaves a
first-order boundary bias that the usual undersmoothing does not
remove, a failure quantified in Section~\ref{sec5}. At interior points
both features are present but inactive beyond the moment conditions of
Assumption~\ref{Ass3}, so \eqref{eq:product_kernel} is a single specification,
not separate cases.

In the propensity score case of Example~2, $U = e(X)$ is scalar,
points $u \in (0,1)$ are interior for both groups, $K_{u,d}$ reduces
to the interior kernel, and the weight selects units with $D_i = d$
and propensity score within bandwidth $h^{(l)}_d$ of $u$, as in the
standard framework. In the regression discontinuity case of
Example~3, with $u = z_0$, each regime is in the boundary case, and
each component is estimated from its own side of the cutoff with a
one-sided kernel, which is the kernel analog of the one-sided
limits that identify the object. In the bunching design of
Section~\ref{sec8}, with $u = (x,0)$, the regime-$0$ component is in
the degenerate case and is estimated from the units with $Z_i = 0$,
smoothing only in $X$; the regime-$1$ component is in the boundary
case and is estimated from the units with $Z_i > 0$, with the
one-sided kernel in $Z$, which implements the limit as
$Z \downarrow 0$.

\subsection{The Estimator}

Write $\tilde{U}_i^{(l)} = U_i^{(l)} - u$ and
$G^{(l)}_{d,i} = G^{(l)}_d(\tilde{U}_i^{(l)})$. The estimator of the
local conditional MMD for the comparison $(l,d)$ versus $(l',d')$ is
\begin{equation}\label{eq:cmmd_estimator}
\begin{aligned}
\hat{\gamma}_{k}^2(u)
&=
\left\{
    \sum_{i_1\neq i_2}
    G^{(l)}_{d,i_1}\, G^{(l)}_{d,i_2}
\right\}^{-1}
\sum_{i_1\neq i_2}
k\bigl(Y_{i_1}^{(l)},Y_{i_2}^{(l)}\bigr)\,
G^{(l)}_{d,i_1}\, G^{(l)}_{d,i_2} \\
&\quad+
\left\{
    \sum_{j_1\neq j_2}
    G^{(l')}_{d',j_1}\, G^{(l')}_{d',j_2}
\right\}^{-1}
\sum_{j_1\neq j_2}
k\bigl(Y_{j_1}^{(l')},Y_{j_2}^{(l')}\bigr)\,
G^{(l')}_{d',j_1}\, G^{(l')}_{d',j_2} \\
&\quad-
\frac{2}{
    \displaystyle\sum_{i=1}^{n_l} G^{(l)}_{d,i}
    \cdot
    \sum_{j=1}^{n_{l'}} G^{(l')}_{d',j}
}
\sum_{i=1}^{n_l}\sum_{j=1}^{n_{l'}}
k\bigl(Y_i^{(l)},Y_j^{(l')}\bigr)\,
G^{(l)}_{d,i}\, G^{(l')}_{d',j}.
\end{aligned}
\end{equation}
The formula is the same whether $u$ is interior, on the boundary of
either regime's support, or at a mass point; only the weights change,
as specified in \eqref{eq:boundary_weights}. Section~\ref{sec5} shows
that $\hat{\gamma}^2_k(u)$ is consistent for $\gamma^2_k(u)$ in all
cases.

\begin{remark}[Structure of the estimator]
The estimator replicates, at the sample level, the three-term
decomposition of $\gamma^2_k(u)$ in Section~\ref{sec3}. The first two
terms estimate $m^{(l)}_d(u)$ and $m^{(l')}_{d'}(u)$. Their
normalizers equal $(\sum_i G_i)^2 - \sum_i G_i^2$, which excludes
diagonal pairs and removes the bias that would arise from evaluating
$k$ at identical observations, yielding a U-statistic. The third term
estimates the cross term $m^{(l,l')}_{dd'}(u)$ using all pairs across
the two groups; no diagonal exclusion is needed, since $i$ and $j$
index disjoint regime subgroups or distinct populations, and no joint
conditioning of the two groups at a common covariate value is
required.
\end{remark}

\begin{remark}[Effective sample sizes]\label{rem:ess}
The rates in Section~\ref{sec5} are governed by
\[
    t_n = n_{ld}\,\bigl(h^{(l)}_d\bigr)^{q_{u,d}}
        + n_{l'd'}\,\bigl(h^{(l')}_{d'}\bigr)^{q_{u,d'}},
    \qquad
    n_{ld} := \#\{i : D_i^{(l)} = d\}.
\]
In the exogeneity test case ($l = l'$, $d \neq d'$), both groups come from
the same population, so $n_{ld}$ and $n_{ld'}$ count the units in
each regime of population $l$. In the validation of a simulated
model test ($d = d'$, $l \neq l'$), the groups come from the observed and
the simulated samples. At boundary points, only one side of the
kernel window carries observations of each regime, which reduces the
local effective sample size by a constant factor quantified in
Section~\ref{sec5}. In the degenerate case, the regime-$d$ component
is smoothed only in the $p$ directions of $X$, so its effective sample
size grows at the faster rate $n_{ld}\,(h^{(l)}_d)^{p}$.
\end{remark}


\section{Inference}\label{sec5}

The asymptotic analysis proceeds in two steps. We first delimit the
selection mechanisms for which standard kernel-based distributional
tests are designed, and characterize how such tests fail when applied,
outside their maintained assumptions, at points where selection is
irregular. We then show that the estimator of Section~\ref{sec4},
with its regime-specific and boundary-corrected weights, yields valid
asymptotic inference for the local hypothesis
\eqref{eq:hypothesis_local} at every point satisfying
Assumption~\ref{Ass:overlap}, including those at which existing tests
fail.

Throughout, the comparison $(l,d)$ versus $(l',d')$ and the evaluation
point $u$ are fixed. Recall that $\psi^{(l)}_d(u)$ denotes the kernel
mean embedding of Section~\ref{sec3}, and $N^{(l)}_d(u)$ and $q_{u,d}$
the local support and the smoothing dimension of
Assumption~\ref{Ass:geometry}.

\subsection{Regular and Irregular Selection}\label{sec5.1}

\begin{definition}[Regular selection at $u$]\label{def:GS}
Selection is \emph{regular at $u$}, written $u \in \mathcal{W}_S$, if
for each regime entering the comparison the map
$v \mapsto P^{(l)}(D^{(l)} = d \mid U^{(l)} = v)$ is $(\nu+1)$-times
continuously differentiable and strictly positive on a neighborhood
of $u$.
\end{definition}

If $u \in \mathcal{W}_S$, both regimes are in the interior case of
Assumption~\ref{Ass:geometry}, and the observed conditional law is
smooth near $u$ wherever the outcome primitives are. If
$u \notin \mathcal{W}_S$, at least one regime is in the boundary or
the degenerate case.

\begin{remark}[Leading examples]\label{rem:GS_examples}
\textit{Propensity score matching with $U = e(X)$:}
$P(D=1 \mid U=u) = u$, so every $u \in (0,1)$ is in $\mathcal{W}_S$.
\textit{Sharp regression discontinuity with
$D = \mathbf{1}\{Z \ge z_0\}$:} at $u = (x, z_0)$ both regimes are in
the boundary case, on opposite sides of $z_0$, so
$u \notin \mathcal{W}_S$.
\textit{Bunching (Section~\ref{sec8}):} at $u = (x,0)$, regime $0$ is
in the degenerate case and regime $1$ in the boundary case, so
$u \notin \mathcal{W}_S$.
\end{remark}

\subsection{Smoothness and Regularity Conditions}\label{sec5.2}

\begin{assumption}[Regime-specific smoothness up to the boundary]
\label{Ass6}
For each regime $(l,d)$ entering the comparison, the map
$v \mapsto \psi^{(l)}_d(v)$ from $N^{(l)}_d(u)$ to $\mathcal{H}_k$ is
$(\nu+1)$-times continuously differentiable, with all derivatives up to
order $\nu+1$ extending continuously to $u$. At boundary points
differentiability is one-sided, and in the degenerate case it refers
to the $X$ directions only.
\end{assumption}

Because every term of $\gamma^2_k$ is an inner product of embeddings,
Assumption~\ref{Ass6} implies that the maps
$(v,v') \mapsto \langle \psi^{(l)}_d(v), \psi^{(l')}_{d'}(v')
\rangle_{\mathcal{H}_k}$ entering the bias expansions are smooth on
$N^{(l)}_d(u) \times N^{(l')}_{d'}(u)$. 

Assumption~\ref{Ass6} differs from the smoothness conditions of
standard kernel-based distributional tests in two respects. First,
smoothness is imposed within each regime, on the regime-conditional
law, rather than on the conditional law of the pooled data, which is
discontinuous wherever $P(D=d \mid U=v)$ is and therefore cannot be
smooth on an open neighborhood of $u$ under irregular selection.
Second, differentiability is required only up to the boundary of each
regime's support. If $u \in \mathcal{W}_S$, these conditions reduce to
the standard ones and the framework coincides with existing tests. If
$u \notin \mathcal{W}_S$, the standard conditions fail at $u$ while
the present ones remain well posed.

\begin{remark}[Primitives for Assumption~\ref{Ass6}]
\label{rem:ass6_primitives}
Since $k$ is bounded, Assumption~\ref{Ass6} holds whenever
$P^{(l)}_{Y \mid U=v, D=d}$ has a density in $y$ whose derivatives in
$v$ up to order $\nu+1$ exist, are continuous up to the boundary of
$N^{(l)}_d(u)$, and are integrable in $y$. Under the separable model,
this holds when $\mu^{(l)}(\cdot, d)$ and the conditional law of
$\varepsilon^{(l)}(d)$ given $(U^{(l)} = v, D^{(l)} = d)$ vary smoothly
with $v$ within the regime. No smoothness of $P(D=d \mid U=v)$ across
regimes is required: the jump in the selection probability is
precisely what the regime-specific formulation accommodates.
\end{remark}

\begin{assumption}[Bandwidth]\label{Ass4}
For each regime $(l,d)$ entering the comparison, as
$n_{ld} \to \infty$,
\[
    h^{(l)}_d \to 0, \qquad
    n_{ld}\,\bigl(h^{(l)}_d\bigr)^{q_{u,d}} \to \infty, \qquad
    n_{ld}\,\bigl(h^{(l)}_d\bigr)^{q_{u,d}+2(\nu+1)} \to 0.
\]
\end{assumption}

The last condition is the undersmoothing requirement that removes the
$O(h^{\nu+1})$ bias of the estimator, \emph{given} the boundary-corrected
weight of Assumption~\ref{Ass:bk}. Without that correction, no
condition of this form controls the boundary bias
(Proposition~\ref{prop:bias}(ii)), which is why
Assumptions~\ref{Ass:bk} and~\ref{Ass4} operate jointly.

\begin{assumption}[Regularity of subgroup densities]\label{Ass5}
For each regime $(l,d)$ entering the comparison,
$P(D^{(l)} = d) > 0$, and the conditional density of $U^{(l)}$ given
$D^{(l)} = d$ (of $X^{(l)}$ given $D^{(l)} = d$ and $Z^{(l)} = z$, in
the degenerate case) is $(\nu+1)$-times continuously differentiable on
$N^{(l)}_d(u)$, with derivatives extending continuously to $u$ and
limit $\bar f^{(l)}_d(u) > 0$ at $u$.
\end{assumption}

The positive limit $\bar f^{(l)}_d(u)$ is the quantitative counterpart
of Assumption~\ref{Ass:overlap}: it guarantees that a window of width
$h$ around $u$ contains of the order of
$n_{ld}\,h^{q_{u,d}}$ observations of regime $d$, so that the
normalizers of \eqref{eq:cmmd_estimator} are bounded away from zero in
probability.

\subsection{Failure of Standard Tests under Irregular Selection}
\label{sec5.3}

Existing kernel-based distributional tests maintain that the two
compared samples share a common covariate support and that the
observed conditional law is smooth on an open neighborhood of the
evaluation point. Both conditions fail by construction when
$u \notin \mathcal{W}_S$. The proposition below makes the consequence
precise and shows that the estimator of Section~\ref{sec4} avoids it.

\begin{proposition}[Standard MMD tests under irregular selection]
\label{prop:bias}
Let Assumptions~\ref{Ass1}, \ref{Ass:geometry}--\ref{Ass5} hold, and let
$u \notin \mathcal{W}_S$.
\begin{enumerate}[label=(\roman*)]
  \item Any procedure whose validity rests on a common covariate support
        for the two compared samples and on smoothness of the observed
        conditional law on an open neighborhood of $u$ does not apply at
        $u$: both conditions fail by construction.

        \emph{Our approach} replaces them with overlap in the limit
        (Assumption~\ref{Ass:overlap}) and smoothness within each regime's
        support (Assumption~\ref{Ass6}).

  \item Let $\hat{\gamma}^{2}_{k,\mathrm{std}}(u)$ denote the statistic
      obtained with symmetric interior kernels of order $\nu$. At
      interior points, these kernels yield bias of order $h^{\nu+1}$,
      which undersmoothing makes negligible. If $u$ is in the boundary
      case for some regime, the first moment of the kernel on the
      half-line does not vanish, so the component estimator carries
      bias of order $h$ in the $Z$ direction, larger than $h^{\nu+1}$
      for every $\nu \geq 1$. Under $H_0$, $t_n\,\hat{\gamma}^{2}_{k,\mathrm{std}}(u)$ then diverges along a
        nonempty range of bandwidth sequences admissible under the usual
        interior conditions.

\emph{Our approach} uses the one-sided weights of
Assumption~\ref{Ass:bk}, whose moments vanish on the half-line, so
undersmoothing is again sufficient to make the bias negligible.
\end{enumerate}
Proof: Appendix~\hyperref[proof:prop1]{A.1}.
\end{proposition}

 Without overlap, the deficiency is
one of {identification}: no comparison is defined at $u$, and
Assumption~\ref{Ass:overlap} relaxes the standard overlap condition. On the other hand, without {smoothness}, the object is identified, but another problem arises. At a boundary, the conditional
distribution is smooth only on one side of $u$. At a mass point, $U$ has
no density in the $Z$ direction. Assumption~\ref{Ass6} requires
smoothness only within each regime's support (one-sided at a boundary, in
the $X$ directions only at a mass point), and the weights of
Assumption~\ref{Ass:bk} use exactly this regime-specific smoothness.

\subsection{Main Asymptotic Results}\label{sec5.4}

Let
\[
    t_n = n_{ld}\,\bigl(h^{(l)}_d\bigr)^{q_{u,d}}
        + n_{l'd'}\,\bigl(h^{(l')}_{d'}\bigr)^{q_{u,d'}},
    \qquad
    \frac{n_{ld}\,(h^{(l)}_d)^{q_{u,d}}}{t_n} \to \rho \in (0,1),
\]
as in Remark~\ref{rem:ess}. The key step in every proof is the same:
conditioning on $D = d$ before the Taylor expansion, and expanding
within $N^{(l)}_d(u)$ with the boundary-corrected weight, makes every
bias term of order $h^{\nu+1}$, so the standard arguments for
nonparametric U-statistics apply within each regime.

\begin{lemma}[Consistency]\label{lemmaconsistency}
Under Assumptions~\ref{Ass1}-~\ref{Ass5},
\[
    \hat{\gamma}^{2}_{k}(u) \xrightarrow{p} \gamma^{2}_{k}(u).
\]
Proof: Appendix~\hyperref[prooflema1]{A.2}.
\end{lemma}

\begin{lemma}[Null distribution]\label{lemmanull}
Under the assumptions of Lemma~\ref{lemmaconsistency}, if
$\gamma^2_k(u) = 0$,
\[
    t_n\,\hat{\gamma}^{2}_{k}(u) \xrightarrow{d} W_u
    := \sum_{r \ge 1} \lambda_{r} \bigl(\xi_r^2 - 1\bigr),
\]
where $\{\xi_r\}$ are independent standard normal variables and
$\{\lambda_r\}$ are the eigenvalues, with respect to the common
distribution $P^{(l)}_{Y \mid U=u, D=d} = P^{(l')}_{Y \mid U=u, D=d'}$,
of the double-centred kernel $\tilde k$, scaled by constants that
depend on $\rho$ and on $\bar f^{(l)}_d(u)$ and
$\bar f^{(l')}_{d'}(u)$.

\setlength{\parindent}{0pt}Proof: Appendix~\hyperref[prooflema3]{A.3}.
\end{lemma}

\begin{lemma}[Asymptotic normality under fixed alternatives]
\label{lemmanormal_alt}
Under the assumptions of Lemma~\ref{lemmaconsistency}, if
$\gamma^2_k(u) > 0$,
\[
    \sqrt{t_n}\,\bigl(\hat{\gamma}^{2}_{k}(u) - \gamma^{2}_{k}(u)\bigr)
    \xrightarrow{d}
    \mathcal{N}\bigl(0, \sigma^2_u\bigr),
\]
where $\sigma^2_u$ is given in Appendix~\ref{appA}, with the subgroup
densities entering through their limits $\bar f^{(l)}_d(u)$.\\
Proof: Appendix~\hyperref[prooflema2]{A.4}.
\end{lemma}

\begin{remark}[Relationship to
\citet{yan2025distancekernelbasedmeasuresglobal}]
\label{rem:contrast_yan}
Lemma~\ref{lemmanull} establishes the same weighted chi-squared limit
as the local theory of \citet{yan2025distancekernelbasedmeasuresglobal},
under assumptions that do not require the two covariate distributions
to share a common support and that impose smoothness only within each
regime, up to its boundary. If $u \in \mathcal{W}_S$, the two sets of
conditions coincide. If $u \notin \mathcal{W}_S$, theirs fail while
ours remain well posed, so the present result is an extension. The proof differs in one step: the Taylor
expansions behind the bias calculation and the degeneracy of the
first-order Hoeffding projection are performed within
$N^{(l)}_d(u)$, conditional on $D = d$, with the weight of
Assumption~\ref{Ass:bk}. With a symmetric interior kernel instead,
the first-order projection retains the boundary bias and the scaled
statistic can diverge under $H_0$
(Proposition~\ref{prop:bias}(ii)).
\end{remark}

\begin{corollary}[Asymptotic size]\label{lemmasize}
Let the assumptions of Lemma~\ref{lemmaconsistency} hold, and let
$\hat{c}_{1-\alpha}(u) \xrightarrow{p} c_{1-\alpha}(u)$, the
$(1-\alpha)$ quantile of $W_u$. Under $H_0$,
\[
    \mathbb{P}\bigl(t_n\,\hat{\gamma}^2_k(u) > \hat{c}_{1-\alpha}(u)\bigr)
    \to \alpha .
\]
Proof: Appendix~\hyperref[proofsize]{A.5}.
\end{corollary}

\section{Power against Local Alternatives}\label{sec6}

We study power against departures from $H_0$ that shrink with the
sample size, following the parametrization of
\citet[Theorem~13]{JMLR:v13:gretton12a}. Consider a sequence of
distributions $P_n$ under which, for $v$ in a neighbourhood of $u$, the
conditional law of the outcome in the second group is perturbed so that
\[
    \psi^{(l')}_{d'}(u) = \psi^{(l)}_d(u) + \delta_n\,e,
\]
where $e \in \mathcal{H}_k$ is a fixed direction with
$\|e\|_{\mathcal{H}_k} = 1$ and $\delta_n \to 0$, and the assumptions
of Section~\ref{sec5.4} hold uniformly along the sequence. Then
$\gamma^2_{k,n}(u) = \delta_n^2$.

\begin{theorem}[Power against local alternatives]\label{thm:power}
Let the assumptions of Lemma~\ref{lemmaconsistency} hold uniformly along the
sequence. If
$t_n\,\delta_n^2 \to \infty$, then
$\mathbb{P}_n\bigl(t_n\,\hat{\gamma}^2_k(u)
    >  c_{1-\alpha}(u)\bigr) \to 1$.\\
Proof: Appendix~\hyperref[proofpower]{A.6}.
\end{theorem}

The test therefore detects any departure that shrinks more slowly than
$t_n^{-1/2}$, the rate identified by \citet{JMLR:v13:gretton12a} for
the unconditional MMD test.

\section{Simulation}\label{sec7}
We illustrate the finite-sample performance of our test in three designs
based on selection models. The first is a test of exogeneity with
bunching, adapted from the example in \citet{https://doi.org/10.3982/ECTA11231}. It shows the two
advantages of our test: it has power against departures that a mean-based
test cannot detect, and it controls size where the standard conditional
MMD (CMMD) test over-rejects. The second is a test of covariate balance
after propensity score matching, a regular design in which, as expected,
both our test and the standard CMMD test perform well. The third
tests the continuity of the distribution of a predetermined covariate at
the cutoff of a regression discontinuity design, where both regimes are
observed only on one side of the evaluation point.

In all designs, the weights are implemented as the equivalent-kernel
weights of a local linear regression around $u$, run within each regime. These weights depend only on the
covariates and satisfy the moment conditions of
Assumption~\ref{Ass3} at interior points and of Assumption~\ref{Ass:bk}
at boundary points, exactly in the sample and asymptotically
\citep[Section~3.2.2]{fan2018local}. Conditional on the covariates, the arguments
of Section~\ref{sec5} therefore apply to the resulting statistic.

For each simulation scenario, the framework was replicated 
500 times across different total sample sizes 
$N=n_1+ n_2$. In both the simulations and the empirical
application $p$-values are computed from the asymptotic null
distribution of the local MMD statistic, a weighted sum of centred
chi-square variables (Lemma~\ref{lemmanull}), using the moment-matching
approximation of \citet{liu2009} with the weights replaced by their
estimated eigenvalues. The significance level is
$\alpha = 0.05$. In the simulations, bandwidths for $U$ follow
Silverman's rule of thumb.

\begin{remark}
Silverman's rule of thumb does not guarantee the undersmoothing
condition of Assumption~\ref{Ass4}. An alternative is to keep a larger
bandwidth and account for the bias in the critical value, as in
\citet{https://doi.org/10.3982/QE1199}. We leave the bandwidth choice
for future work.
\end{remark}

\textbf{Example 1} [Distributional endogeneity invisible to mean-based tests]
\label{ex:counterexample}
We construct a data-generating process with bunching in which the
conditional mean restriction of \citet{https://doi.org/10.3982/ECTA11231}
has no power, while the proposed local distributional test detects the
violation. The example shows why comparing full conditional
distributions is necessary in these settings.

Let $\{(X_i, Z_i, Y_i)\}_{i=1}^N$ be i.i.d.\ draws from the model
\[
  Y_i = \mu_0 + \mu_1 X_i + \beta_z Z_i + \nu_i,
  \qquad
  \nu_i = s(V_i)\,\varepsilon_i,
  \qquad
  s(v) = 1 + \gamma\bigl(v - \tfrac12\bigr),
  \quad |\gamma| < 2.
\]
Here $X_i \sim \mathcal{N}(0,\sigma_x^2)$, $V_i \sim \mathrm{Uniform}(0,1)$
and $\varepsilon_i \sim \mathcal{N}(0,1)$ are mutually independent. The
regime indicator is $D_i = \mathbf{1}\{V_i \le e(X_i)\}$ with
$e(x)=\Lambda(\beta x)$, $\Lambda$ the logistic function. The treatment
intensity satisfies $Z_i = 0$ if $D_i = 0$ and, given $D_i=1$ and
$X_i=x$, $Z_i \sim \mathrm{Exponential}$ with scale $\exp(a_0 + a_1 x)$,
independent of $V_i$. The coefficient $\beta_z$ is the causal effect of
the treatment intensity on the outcome, which is continuous at
$Z = 0$, as maintained by \citet{https://doi.org/10.3982/ECTA11231}.
Units in regime~$0$ sit at the mass point $Z=0$, while units in
regime~$1$ have a continuous density at $z>0$. With $U_i=(X_i,Z_i)$,
the regime-0 support is the line $\{(x,0)\}$ and the regime-1 support
is $\{(x,z): z>0\}$, so at $(x,0)$ regime~$0$ is in the degenerate case
and regime~$1$ in the boundary case of Assumption~\ref{Ass:geometry}.
The null hypothesis at $u_0=(x_0,0)$ is
\[
  H_0:\; P(Y_i \mid U_i = u_0, D_i=1) = P(Y_i \mid U_i = u_0, D_i=0),
\]
where the regime-1 side is the limit $z\downarrow 0$. Since
$\beta_z Z_i \to 0$ as $Z_i \downarrow 0$, the treatment effect does not
enter this comparison. When $\gamma=0$, $\nu_i$ is $\mathcal{N}(0,1)$
and independent of $(V_i,Z_i,D_i)$, so $H_0$ holds. When
$\gamma\neq 0$, the variance of $\nu_i$ depends on $V_i$, which also
drives selection into $D_i$.

Mean-based tests have no power against this alternative. For any
$(x,z)$ and $d\in\{0,1\}$, since $\varepsilon_i$ is independent of
$(X_i,Z_i,V_i)$,
\[
  \mathbb{E}[Y_i \mid X_i=x, Z_i=z, D_i=d]
  = \mu_0 + \mu_1 x + \beta_z z
  + \mathbb{E}[s(V_i)\mid X_i=x,Z_i=z,D_i=d]\;\mathbb{E}[\varepsilon_i]
  = \mu_0 + \mu_1 x + \beta_z z,
\]
which is continuous at $z = 0$. The conditional mean restriction of
\citet{https://doi.org/10.3982/ECTA11231} therefore holds for every
$\gamma$, and any test comparing only conditional means has no power
against this alternative, whatever the sample size. Because the
outcome varies with $Z$ within regime~$1$, the example also exercises
the boundary correction of Assumption~\ref{Ass:bk}: a symmetric kernel
in the $Z$ direction would leave a bias of order $h$ in the regime-1
component (Proposition~\ref{prop:bias}(ii)).

\begin{figure}[H]
  \centering
  \includegraphics[width=1\textwidth]{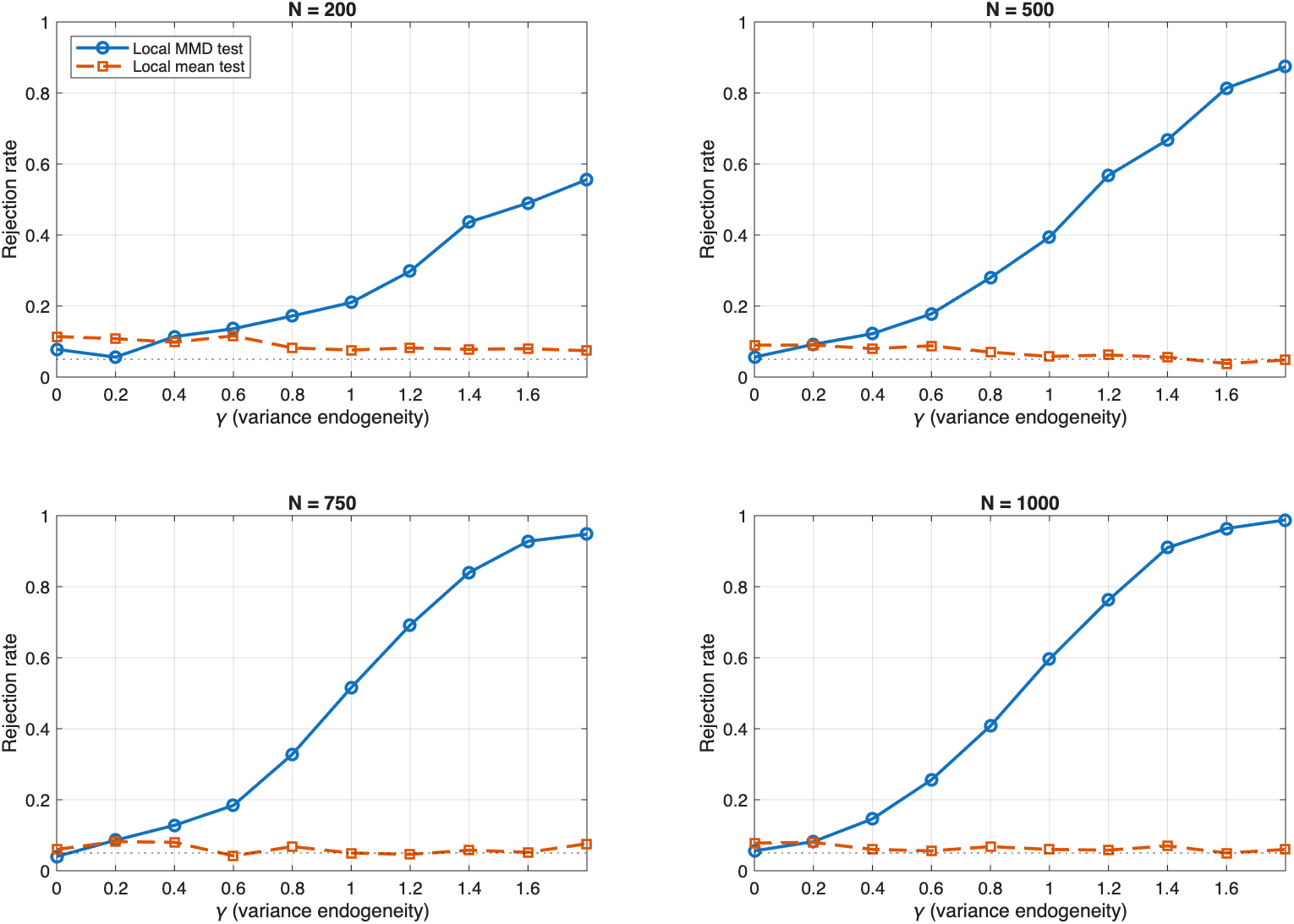}
  \caption{Power of this paper's local conditional MMD test as a function of the
  variance-endogeneity parameter $\gamma$, by sample size $N$. Dotted
  line: nominal level $\alpha=0.05$.}
  \label{fig:counterexample}
\end{figure}

Figure~\ref{fig:counterexample} shows the results. Under $\gamma = 0$, the rejection
rate of this paper's local MMD test is between 0.04 and 0.08, against a nominal
level of 0.05. The rejection rate of the local mean test does not vary with
$\gamma$, as implied by the derivation above: it stays between 0.04 and
0.12 for all values of $\gamma$ and $N$, slightly above the nominal level at $N = 200$ and
close to it for larger samples. In contrast, the power of our local MMD
test increases with $\gamma$ and with $N$: at $\gamma = 1.2$ it is 0.30,
0.57, 0.69, and 0.76 for $N = 200$, 500, 750, and 1000, respectively.

\medskip

Table~\ref{tab:boundary_bz1} compares our test with the standard
conditional MMD (CMMD) test of \citet{yan2025distancekernelbasedmeasuresglobal}, which uses a kernel
symmetric around $u_0$, in the design with $\beta_z = 1$. Under the null
($\gamma = 0$), our test rejects between 6\% and 8\% of the time for all
sample sizes, close to the nominal level of 5\%, and its statistic is
centered at zero. The CMMD test, in contrast, over-rejects, and its size
grows with the sample size: 0.27, 0.46, and 0.60 for $N = 200$, 500, and
1000. The reason is visible in the last two columns. Under the null, the
mean of the CMMD statistic stays around 0.04--0.05 for every $N$, while its
standard deviation falls from 0.04 to 0.02. The bias shrinks more slowly than
the sampling noise, so it becomes large relative to it as the sample grows. This is
the behavior predicted by Proposition~\ref{prop:bias}(ii): the
symmetric kernel averages regime-1 observations with $Z > 0$, whose
outcomes carry the shift $\beta_z Z$. Because of this distortion, the
higher rejection rates of the CMMD test for $\gamma > 0$ do not reflect
higher power. Its statistic moves little with $\gamma$ (from 0.05 to
0.08--0.09), whereas the mean of our statistic increases from 0.00 to
0.16--0.17, tracking the departure from the null. The cost of the boundary
correction is a larger standard deviation of the statistic, which is why
our test needs larger samples to reach high power; at $N = 1000$, it
rejects 84\% of the time at $\gamma = 1.2$ and 100\% at $\gamma = 1.8$.

\begin{table}[htbp]
\centering
\caption{Proposed versus standard local MMD test, $\beta_z = 1$}
\label{tab:boundary_bz1}
\begin{tabular}{rr cc cc cc}
\toprule
& & \multicolumn{2}{c}{Rejection rate}
  & \multicolumn{2}{c}{This Paper statistic}
  & \multicolumn{2}{c}{CMMD statistic} \\
\cmidrule(lr){3-4} \cmidrule(lr){5-6} \cmidrule(lr){7-8}
$N$ & $\gamma$ & This Paper & CMMD & Mean & SD & Mean & SD \\
\midrule
200  & 0.0 & 0.08 & 0.27 & 0.00 & 0.08 & 0.05 & 0.04 \\
     & 0.6 & 0.12 & 0.26 & 0.02 & 0.08 & 0.05 & 0.03 \\
     & 1.2 & 0.39 & 0.50 & 0.09 & 0.10 & 0.06 & 0.04 \\
     & 1.8 & 0.69 & 0.74 & 0.17 & 0.12 & 0.09 & 0.04 \\
\addlinespace
500  & 0.0 & 0.06 & 0.46 & 0.00 & 0.04 & 0.05 & 0.02 \\
     & 0.6 & 0.17 & 0.42 & 0.02 & 0.05 & 0.05 & 0.02 \\
     & 1.2 & 0.61 & 0.81 & 0.08 & 0.07 & 0.06 & 0.02 \\
     & 1.8 & 0.95 & 0.97 & 0.16 & 0.07 & 0.09 & 0.02 \\
\addlinespace
1000 & 0.0 & 0.08 & 0.60 & 0.00 & 0.02 & 0.04 & 0.02 \\
     & 0.6 & 0.28 & 0.61 & 0.02 & 0.03 & 0.05 & 0.02 \\
     & 1.2 & 0.84 & 0.92 & 0.08 & 0.05 & 0.06 & 0.02 \\
     & 1.8 & 1.00 & 1.00 & 0.16 & 0.06 & 0.08 & 0.02 \\
\bottomrule
\end{tabular}

\vspace{0.3em}
\begin{minipage}{0.85\linewidth}
\footnotesize \textit{Notes:} Rows with $\gamma = 0$ report size (nominal
level 5\%). ``This Paper'' is the boundary-corrected test; ``CMMD'' uses
a kernel symmetric around $u_0$ (Yan et al., 2025).
\end{minipage}
\end{table}

\textbf{Example 2} [Propensity Score balancing test]

In propensity score matching, the propensity score $e(X) = P(D = 1 \mid X)$
is correctly specified only if it satisfies the balancing property
$X \perp D \mid e(X)$. Our test checks whether the whole joint
distribution of the covariates is the same in the two groups at a given
value of the score:
\[
  H_0:\; P (X \mid e(X) = u_0,\, D = 1) = P({X \mid e(X) = u_0,\, D = 0}).
\]
In the notation of Section~\ref{sec2}, the outcome is the vector of
covariates, $Y = X \in \mathbb{R}^{10}$, the conditioning variable is the
score, $U = e(X)$, and $D \mid U \sim \text{Bernoulli}(U)$. This is a
{regular} design: $U$ has a continuous density in both groups around
$u_0 = 0.5$, so $u_0$ is an interior point of both supports and no boundary
correction is needed. We use it as a benchmark to check that our test also
performs well when the standard CMMD test is valid.

The covariates are generated as $X \sim N(0, I_{10})$, and the score is the
correctly specified logit $e(X) = \Lambda(X'\beta)$.
Treatment is drawn as $D \mid X \sim \text{Bernoulli}(e(X))$, so that
$X \perp D \mid e(X)$ holds by construction. To generate violations of the
balancing property, we shift the covariates of treated units,
$Y = X + c\,D\,s$, where $s = \mathbf{1}_{10}/\sqrt{10}$ is a unit vector
that shifts all covariates equally and $c \in [0, 1]$ measures the size of
the violation, equal to the Euclidean norm of the shift; $c = 0$
corresponds to $H_0$. We evaluate the test at $u_0 = 0.5$.

\begin{figure}[H]
  \centering
  \includegraphics[width=1\textwidth]{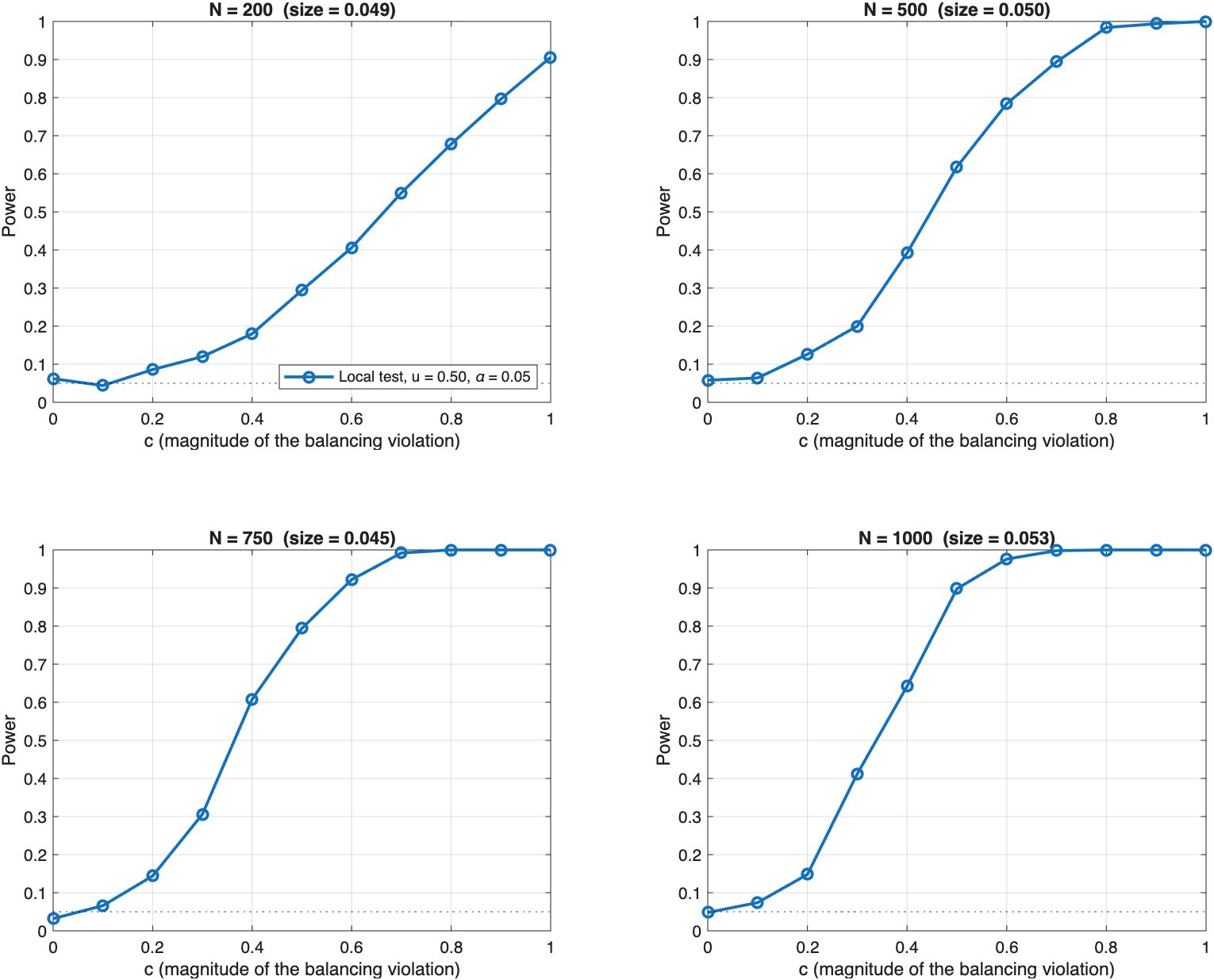}
  \caption{Power of this paper's local conditional MMD test as a function of the balancing violation parameter $c$, by sample size $N$. Dotted
  line: nominal level $\alpha=0.05$.}
  \label{fig:psm}
\end{figure}

Figure~\ref{fig:psm} shows the power of our test as a function of $c$.
Size is close to the nominal level for all sample sizes, between 0.045 and
0.053, and power increases with both $c$ and $N$: at $c = 0.4$, it rises
from about 0.18 for $N = 200$ to about 0.64 for $N = 1000$.

\medskip

Table~\ref{tab:psm_yan} compares our test with the standard CMMD test. Both
tests control size, with rejection rates between 0.04 and 0.07 under the
null, and the means of the two statistics are close for every $c$. This is
expected: since $u_0$ is an interior point, the symmetric kernel of the
CMMD test is unbiased to first order, and the two tests estimate the same
quantity. The CMMD test is more powerful. At $c = 0.4$, it rejects 31\%,
71\%, and 93\% of the time for $N = 200$, 500, and 1000, compared with
21\%, 42\%, and 68\% for our test. The difference comes from the variance:
our statistic has a standard deviation about 1.5 to 2 times larger, the
cost of the local polynomial weights that make it robust to irregular
selection. This example therefore shows the price of that robustness when
it is not needed, while Example~1 shows its benefit when it is.

\begin{table}[htbp]
\centering
\caption{Propensity score balancing: our test versus the standard CMMD test}
\label{tab:psm_yan}
\begin{tabular}{rr cc cc cc}
\toprule
& & \multicolumn{2}{c}{Rejection rate}
  & \multicolumn{2}{c}{This paper statistic}
  & \multicolumn{2}{c}{CMMD statistic} \\
\cmidrule(lr){3-4} \cmidrule(lr){5-6} \cmidrule(lr){7-8}
$N$ & $c$ & This paper & CMMD & Mean & SD & Mean & SD \\
\midrule
200  & 0.0 & 0.05 & 0.04 & 0.00 & 0.01 & 0.00 & 0.00 \\
     & 0.2 & 0.07 & 0.09 & 0.00 & 0.01 & 0.00 & 0.00 \\
     & 0.4 & 0.21 & 0.31 & 0.01 & 0.01 & 0.01 & 0.01 \\
     & 0.6 & 0.42 & 0.68 & 0.01 & 0.01 & 0.01 & 0.01 \\
     & 1.0 & 0.92 & 1.00 & 0.04 & 0.02 & 0.03 & 0.01 \\
\addlinespace
500  & 0.0 & 0.06 & 0.07 & 0.00 & 0.00 & 0.00 & 0.00 \\
     & 0.2 & 0.08 & 0.15 & 0.00 & 0.00 & 0.00 & 0.00 \\
     & 0.4 & 0.42 & 0.71 & 0.01 & 0.01 & 0.01 & 0.00 \\
     & 0.6 & 0.78 & 0.97 & 0.01 & 0.01 & 0.01 & 0.00 \\
     & 1.0 & 1.00 & 1.00 & 0.04 & 0.01 & 0.03 & 0.01 \\
\addlinespace
1000 & 0.0 & 0.06 & 0.06 & 0.00 & 0.00 & 0.00 & 0.00 \\
     & 0.2 & 0.16 & 0.29 & 0.00 & 0.00 & 0.00 & 0.00 \\
     & 0.4 & 0.68 & 0.93 & 0.01 & 0.00 & 0.01 & 0.00 \\
     & 0.6 & 0.98 & 1.00 & 0.01 & 0.01 & 0.01 & 0.00 \\
     & 1.0 & 1.00 & 1.00 & 0.04 & 0.01 & 0.03 & 0.01 \\
\bottomrule
\end{tabular}

\vspace{0.3em}
\begin{minipage}{0.85\linewidth}
\footnotesize \textit{Notes:} Rows with $c = 0$ report size (nominal level
5\%). ``CMMD'' uses a kernel symmetric around $u_0$ (Yan et al., 2025).
\end{minipage}
\end{table}

\newpage
\textbf{Example 3} [Continuity of covariates in a regression discontinuity
design]

In a sharp regression discontinuity design, treatment is
$D = \mathbf{1}\{Z \ge z_0\}$, where $Z$ is the running variable and $z_0$
the cutoff. The standard validity check compares the means of
predetermined covariates on both sides of the cutoff. However, the
justification of the design, that agents have only imprecise control over
$Z$, implies that the whole distribution of every predetermined
characteristic is continuous at $z_0$ \citep{LEE2008675}. With $Y$ a predetermined covariate and $U = Z$, our test
checks this implication directly:
\[
  H_0:\;
  \lim_{z \uparrow z_0} P_{Y \mid Z = z,\, D = 0}
  = \lim_{z \downarrow z_0} P_{Y \mid Z = z,\, D = 1}.
\]
Unlike the bunching example, both regimes are boundaries here: regime~0
has $Z < z_0$ and regime~1 has $Z \ge z_0$, and each is extrapolated to the
cutoff from its own side with one-sided weights ($q_{u,d} = 1$ for both).

The running variable is generated as $Z \sim N(0, 1)$, with cutoff
$z_0 = 0$, and the covariate as $Y = 0.5\,Z + \varepsilon$, so that its
conditional mean is smooth in $Z$ but has a slope. Below the cutoff,
$\varepsilon \sim N(0, 1)$. To generate violations of $H_0$, we change only
the shape of $\varepsilon$ above the cutoff: for $Z \ge z_0$,
$\varepsilon = (G - k)/\sqrt{k}$, with $G \sim \text{Gamma}(k, 1)$ and
$k = 4/(3c)^2$. This standardized gamma variable has mean zero, variance
one, and skewness $2/\sqrt{k} = 3c$. Hence the conditional mean, variance,
and slope of $Y$ in $Z$ are continuous at $z_0$ for every $c$, and only the
skewness and higher moments jump at the cutoff. The parameter
$c \in [0, 1]$ measures the size of the violation; as $c \to 0$,
$k \to \infty$ and the standardized gamma converges to the standard normal,
so $c = 0$ corresponds to $H_0$. By construction, a check based on means,
or even on variances, has no power against these alternatives.

\begin{figure}[H]
  \centering
  \includegraphics[width=1\textwidth]{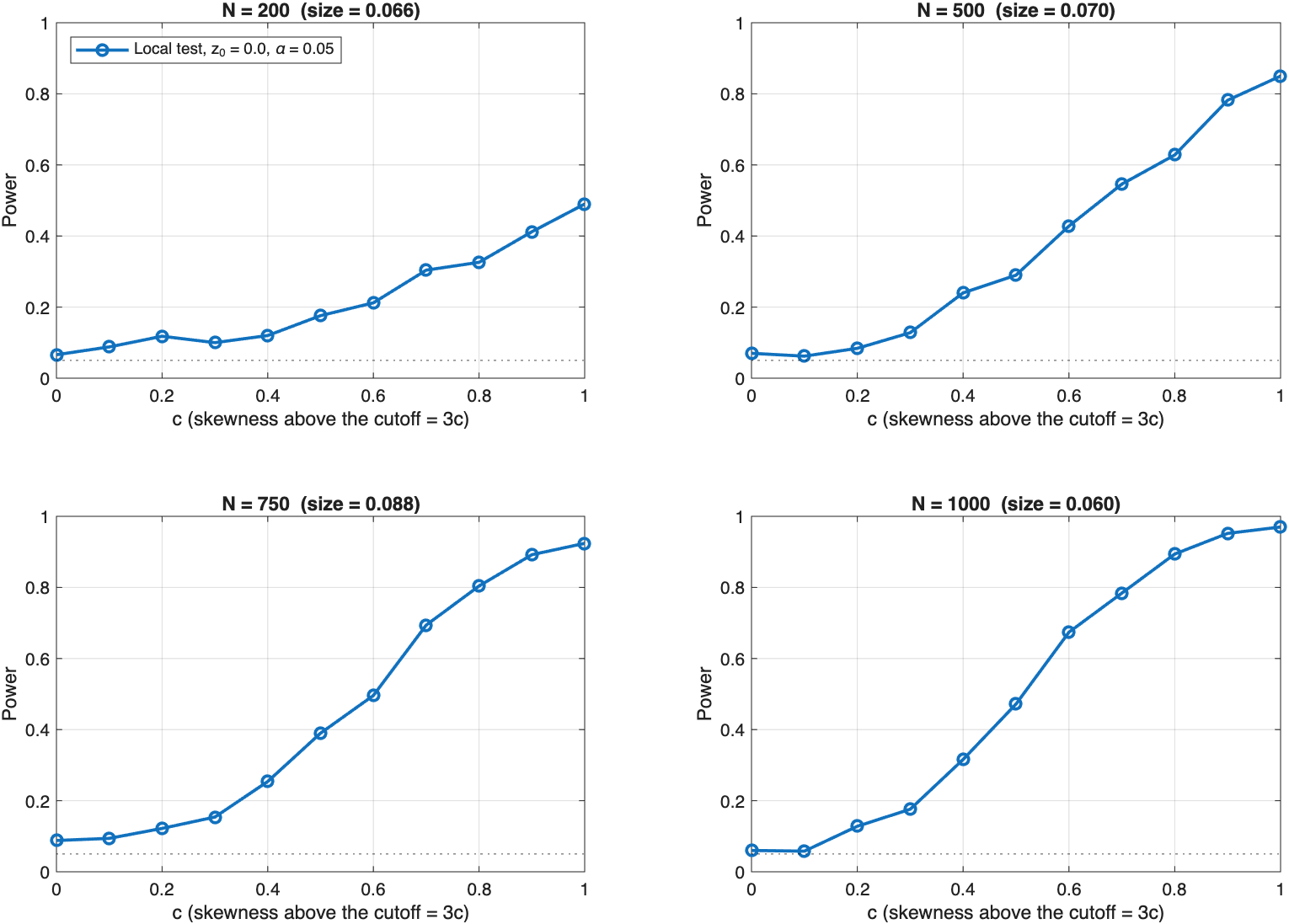}
  \caption{Power of this paper's local conditional MMD test as a function of the violation parameter $c$, by sample size $N$. Dotted
  line: nominal level $\alpha=0.05$.}
  \label{fig:rdd}
\end{figure}

Figure~\ref{fig:rdd} and Table~\ref{tab:rdd} show the results.

\medskip

\begin{table}[h]
\centering
\caption{RDD covariate continuity: our test versus the standard CMMD test}
\label{tab:rdd}
\begin{tabular}{rr cc cc cc}
\toprule
& & \multicolumn{2}{c}{Rejection rate}
  & \multicolumn{2}{c}{This paper's statistic}
  & \multicolumn{2}{c}{CMMD statistic} \\
\cmidrule(lr){3-4} \cmidrule(lr){5-6} \cmidrule(lr){7-8}
$N$ & $c$ & This paper & CMMD & Mean & SD & Mean & SD \\
\midrule
200  & 0.00 & 0.07 & 0.00 & 0.00 & 0.06 & 0.03 & 0.03 \\
     & 0.25 & 0.12 & 0.00 & 0.01 & 0.08 & 0.02 & 0.03 \\
     & 0.50 & 0.18 & 0.02 & 0.03 & 0.10 & 0.02 & 0.03 \\
     & 0.75 & 0.28 & 0.06 & 0.06 & 0.11 & 0.04 & 0.03 \\
     & 1.00 & 0.52 & 0.14 & 0.12 & 0.12 & 0.06 & 0.04 \\
\addlinespace
500  & 0.00 & 0.07 & 0.01 & 0.00 & 0.03 & 0.02 & 0.02 \\
     & 0.25 & 0.13 & 0.01 & 0.01 & 0.04 & 0.01 & 0.01 \\
     & 0.50 & 0.33 & 0.03 & 0.03 & 0.05 & 0.01 & 0.01 \\
     & 0.75 & 0.57 & 0.17 & 0.07 & 0.06 & 0.03 & 0.02 \\
     & 1.00 & 0.86 & 0.43 & 0.12 & 0.07 & 0.06 & 0.02 \\
\addlinespace
1000 & 0.00 & 0.08 & 0.00 & 0.00 & 0.02 & 0.01 & 0.01 \\
     & 0.25 & 0.17 & 0.00 & 0.01 & 0.02 & 0.01 & 0.01 \\
     & 0.50 & 0.46 & 0.09 & 0.03 & 0.03 & 0.01 & 0.01 \\
     & 0.75 & 0.87 & 0.38 & 0.07 & 0.04 & 0.03 & 0.01 \\
     & 1.00 & 0.97 & 0.82 & 0.12 & 0.05 & 0.06 & 0.02 \\
\bottomrule
\end{tabular}

\vspace{0.3em}
\begin{minipage}{0.85\linewidth}
\footnotesize \textit{Notes:} Rows with $c = 0$ report size (nominal level
5\%). ``CMMD'' uses a kernel symmetric around the cutoff (Yan et al., 2025).
\end{minipage}
\end{table}

Under the null ($c = 0$), our test rejects between 7\% and 8\% of the
time, slightly above the nominal level, and its statistic is centered at
zero for every sample size. Its power
increases with the size of the violation and with $N$: at $c = 0.5$ it
rejects 18\%, 33\%, and 46\% of the time for $N = 200$, 500, and 1000, and
at $c = 1$, 52\%, 86\%, and 97\%. Since the mean and the variance of the
covariate are continuous at the cutoff for every $c$, these rejections come
entirely from the change in its skewness and higher moments, which a
mean-based balance check cannot detect.

The standard CMMD test behaves differently. Under the null, its statistic
is centered above zero (with means of 0.03, 0.02, and 0.01), in line with
the boundary bias of a symmetric kernel on both sides of the cutoff
(Proposition~\ref{prop:bias}). Its rejection rate, however, is below 1\%,
so its bootstrap critical value is conservative in this design. As a
result, the CMMD test has little power against small violations: at
$c = 0.5$ and $N = 1000$ it rejects 9\% of the time, compared with 46\% for
our test. Its power approaches ours only for large violations, with 82\%
against 97\% at $c = 1$ and $N = 1000$. The mean of its statistic also
moves little with $c$ (from 0.03 to 0.06 at $N = 200$), whereas ours
increases from 0.00 to 0.12, tracking the departure from the null.

To understand why the CMMD test under-rejects the null hypothesis in the
RDD setting, we compute Yan's statistic with two critical
values: their local bootstrap and the \citet{liu2009} approximation
used for our test, which does not resample. Under the null, our test
rejects in 7\% to 8\% of samples across sample sizes. Yan's test fails
in both versions, and in opposite directions. With the  \citet{liu2009}
critical value, it rejects in 48\% to 63\% of samples, and the rejection
rate grows with the sample size. This is the boundary bias of the
symmetric kernel (Proposition~\ref{prop:bias}): the statistic is centered
above zero, and the bias shrinks more slowly than the sampling noise.
With the local bootstrap, it rejects in less than 1\% of samples. When a
bootstrap sample draws the same donor\footnote{In the local bootstrap, each unit $i$ keeps $U_i$ and receives the outcome $Y_j$ of a unit $j$ drawn with probability proportional to $K((U_i - U_j)/h)$; we call $j$ the donor of $i$.} more than once, the repeated
outcomes inflate the statistic. Near the cutoff, the two regimes'
donor pools are nearly disjoint, so these collisions do not cancel
across regimes. The bootstrap null distribution is therefore shifted
upward, and the shift is larger than the bias of the statistic. The two
failures thus have distinct causes: the over-rejection comes from the
kernel, and the under-rejection from the bootstrap.

\section{Empirical Application: Testing Exogeneity of Television Viewing}
\label{sec8}

We build our application following the example in
\citet{CaetanoCaetanoNielsen2024}, who test, as a first moment condition, and correct for the
endogeneity of television viewing on children's cognitive and
non-cognitive skills. We apply our test to the same data, from the
Panel Study of Income Dynamics Child Development Supplement
(PSID-CDS), which followed children across three waves of interviews
in 1997, 2002, and 2007. Each wave includes a structured time diary,
recorded for one weekday and one weekend day, from which we construct
the treatment variable $Z$: weekly hours of television viewing, defined
as five times the hours watched on the diary weekday plus two times the
hours watched on the diary weekend day. Our outcome variables
are the Passage Comprehension raw score from the Woodcock-Johnson
Psycho-Educational Battery (cognitive skill, $Y_{\text{PC}}$) and
the Behavior Problems Index total score (non-cognitive skill,
$Y_{\text{BPI}}$). The conditioning covariates, collected in $X$, are
total family income in the year prior to the interview, standardized
to zero mean and unit standard deviation within the pooled sample, and
the child's age at the interview.

The estimation sample is restricted to child-wave observations of
children aged 5 to 18 with non-missing family income and completed time
diaries for both a weekday and a weekend day. Following
\citet{CaetanoCaetanoNielsen2024}, we exclude observations for which
the interviewed week was not reported as ``typical'', as well as diaries
that do not cover the full 24-hour day. The only exception is diaries
whose sole missing interval falls between 10 p.m. and 6 a.m., in which
case the missing time is imputed as sleep rather than dropped. After
these restrictions, the pooled panel yields $N=4{,}323$ observations,
spanning three waves.

\begin{figure}[H]
    \centering
    \includegraphics[width=\textwidth]{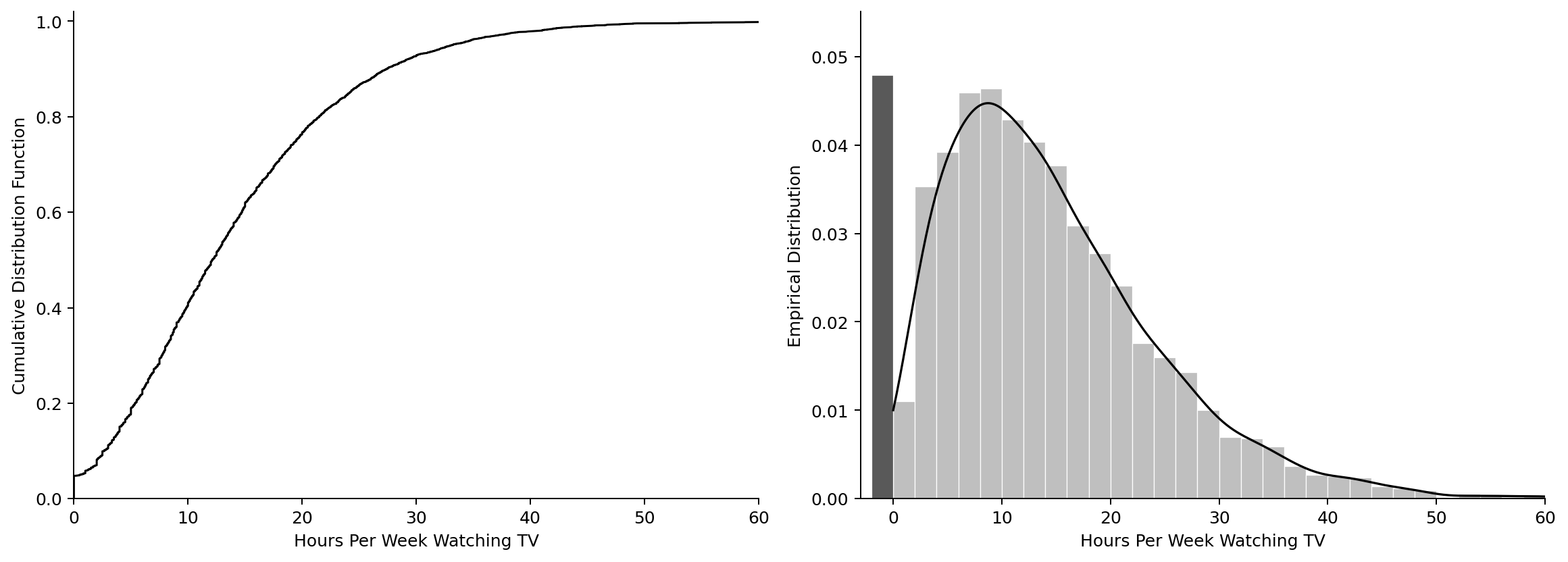}
    \caption{(\citet{CaetanoCaetanoNielsen2024} replication with PSID-CDS data, N=4323). Left: CDF of Z (TV time). Right: kernel density estimate along with the histogram for $Z>0$ (bandwidth scaled to 2). The darker bar is the proportion of observations with Z=0 (4.8\%).}
    \label{fig:bunching}
\end{figure}

Figure~\ref{fig:bunching} displays the distribution of weekly
television viewing. Two features are
immediately apparent. First, there is a pronounced spike at $Z = 0$:
about 5\% of the children in the sample watched no television on
either diary day. Second, the positive portion of the distribution is
continuous and right-skewed, with a mode around ten hours per week and
a long right tail. This continuity is a direct consequence of the
time-diary measurement: because viewing is recorded in seconds from
minute-by-minute activity logs, there is no artificial rounding to
integer hours.

Table~\ref{tab:application} reports the $p$-values of the joint test of
exogeneity of TV viewing, which compares the joint distribution of
cognitive and non-cognitive skills between children who watch no TV and
those who watch a small positive amount, at the nine combinations of the
quartiles of income and age. The test does not reject at the 5\% level at
any point, and rejects at the 10\% level at only one, with a $p$-value of
0.086. We therefore find no evidence that the
distribution of child skills jumps at zero TV viewing, that is, no
evidence against the exogeneity of TV viewing in distribution. These
results should be read as illustrative; the effective sample sizes are
small, between 37 and 84 observations per regime, which limits the power
of the test, and undersmoothing cannot be guaranteed at these bandwidths.

\begin{table}[htbp]
\centering
\caption{Joint test of the exogeneity of TV viewing: $p$-values}
\label{tab:application}
\begin{tabular}{l ccc}
\toprule
& \multicolumn{3}{c}{Age} \\
\cmidrule(lr){2-4}
Income (quantile) & 9.55 & 12.11 & 15.01 \\
\midrule
0.25 & 0.382 {\footnotesize(37)} & 0.148 {\footnotesize(43)} & $>$0.99 {\footnotesize(60)} \\
0.50 & $>$0.99 {\footnotesize(49)} & 0.299 {\footnotesize(65)} & 0.100 {\footnotesize(81)} \\
0.75 & 0.120 {\footnotesize(42)} & 0.086$^{*}$ {\footnotesize(68)} & 0.100 {\footnotesize(84)} \\
\bottomrule
\end{tabular}

\vspace{0.5em}
\begin{minipage}{0.8\linewidth}
\footnotesize \textit{Notes:} $p$-values of the joint test of
cognitive and non-cognitive skills at $Z = 0$, from the null
distribution, at the quartiles of income and age. Minimum effective
sample size across regimes in parentheses. $^{*}$ rejection at 10\%.
The statistic is an unbiased U-statistic and can be negative under
$H_0$; $p > 0.99$ when it falls below the null support.
\end{minipage}
\end{table}

\section{Conclusion}\label{sec:conclusion}

This paper develops a nonparametric test of the equality of conditional
distributions in selection models, which covers tests of exogeneity,
covariate balance, continuity at a cutoff, and validation of simulated
models. Mean-based checks of these hypotheses are blind to departures
that leave the conditional mean unchanged, and existing conditional
distributional tests are not valid where selection is irregular, at
boundaries and mass points of the regimes' supports, which are exactly
the points of interest in regression discontinuity and bunching designs.
Replacing the standard overlap and smoothness conditions with overlap
in the limit and smoothness within each regime, and estimating each
component with regime-specific, boundary-corrected weights, restores
valid inference at these points: the null distribution is the same
weighted chi-squared limit as in the regular case, and the test is
consistent against fixed alternatives. Simulations confirm that the test
controls size where the standard test does not, and detects violations
that mean-based tests cannot. Our test is local; we are working on aggregating it over the covariate space into a global test, and
developing a data-driven bandwidth choice that guarantees undersmoothing
at boundaries and mass points.

\clearpage
\printbibliography
\clearpage

\renewcommand{\appendixpagename}{\centering Appendix}
\begin{appendices}
\begin{center}
    \large 
    \textit{Appendix to ``Nonparametric Test for the Equality of Conditional Distributions in Selection Models''}\\
    \author{Vitória Wendt¹ Cristine Pinto¹ Luís Alvarez²\vspace{.2em}\\\textit{¹ Insper Institute of Education and Research \vspace{.1em}}\\\textit{² University of Sao Paulo\vspace{.1em}}}
    \\
    \today
\end{center}
\vspace{1cm}

\section{Main Proofs}\label{appA}

First, we will introduce some notation for this appendix.
Fix the comparison $(l,d)$ versus $(l',d')$ and the point $u$. Write
$h := h^{(l)}_d$, $h' := h^{(l')}_{d'}$ for the bandwidths, $q := q_{u,d}$,
$q' := q_{u,d'}$ for the dimension of $X$, $G_i := G^{(l)}_{d,i}$ and $G'_j := G^{(l')}_{d',j}$
for the weights in \eqref{eq:product_kernel},
$\bar f := \bar f^{(l)}_d(u)$ and $\bar f' := \bar f^{(l')}_{d'}(u)$
for the limits of the subgroup densities in Assumption~\ref{Ass5},
$l^{(d)} := \{i : D_i^{(l)} = d\}$ with $n_{ld} := |l^{(d)}|$, and
$W_i^{(l)} := (Y_i^{(l)}, U_i^{(l)}, D_i^{(l)})$. All arguments are
conditional on the regime indicators: given them, the observations in
$l^{(d)}$ are i.i.d.\ draws from the law of $(Y^{(l)}, U^{(l)})$ given
$D^{(l)} = d$, and the observations in $l^{(d)}$ and $l'^{(d')}$ are
independent, both when $l \ne l'$ and when $l = l'$ and $d \ne d'$. In
the degenerate case of Assumption~\ref{Ass:geometry}, densities and
changes of variables in $U$ refer to the $p$ coordinates of $X$ only.
Let $\kappa := \int K_{u,d}(t)^2\,dt$ and
$\kappa' := \int K_{u,d'}(t)^2\,dt$, and let $\rho := \lim_{n \to \infty} n_{ld}h^{q}/t_n \in (0,1)$, where
$n := n_{ld} + n_{l'd'}$.

\phantomsection
\label{proof:prop1}
\begin{proof}[Proof of Proposition~\ref{prop:bias}]
\mbox{}

Up to $O_p(t_n^{-1})$ terms from the ratio form
(proof of Lemma~\ref{lemmaconsistency}), the estimate of regime $d$ is centred at
the kernel-weighted average of $\psi_d$ around $u$,
\[
  \bar\psi_d(h) =
  \frac{\int K(t)\,\psi_d(u+ht)\,f_d(u+ht)\,dt}
       {\int K(t)\,f_d(u+ht)\,dt},
\]
where the integrals run over the points $u + ht$ in regime $d$'s support
$N_d(u)$. The bias of the component is $\bar\psi_d(h) - \psi_d(u)$.

\medskip
\noindent\textit{Part (i).}
If $u \notin \mathcal{W}_S$, the support of some regime near $u$ is a
half-space or a hyperplane (Assumption~\ref{Ass:geometry}), not a
neighborhood of $u$. So the two samples share no support near $u$, and
$P_{Y \mid U=v, D=d}$, defined only on $N_d(u)$, cannot be smooth on a
neighbourhood of $u$. The conditions that replace them,
Assumptions~\ref{Ass:overlap} and~\ref{Ass6}, refer only to each
regime's own support and hold in all three cases of
Assumption~\ref{Ass:geometry}.

\medskip
\noindent\textit{Part (ii).}
Let regime $d$ be in the boundary case, with support $z' \ge z$ near $u$, and use a symmetric kernel $g \ge 0$ in $Z$.
Expand $\psi_d f_d$ around $u$ within $N_d(u)$, as in the bias
calculation in the proof of Lemma~\ref{lemmaconsistency}. The first
moments of $g$ in the $X$ directions vanish, but on the half-line the
first moment in $Z$ is $\kappa_1 = \int_0^\infty t\,g(t)\,dt > 0$, so
the term of order $h$ no longer cancels:
\[
  \bar\psi_d(h) = \psi_d(u) + h\,b_d + O(h^2),
  \qquad
  b_d = 2\kappa_1\,\partial_z\psi_d(u).
\]
For a regime in the interior case, a symmetric kernel
gives no term of order $h$, set $b_d = 0$. Under $H_0$ the levels
$\psi_d(u)$ and $\psi_{d'}(u)$ coincide, but $H_0$ does not restrict
their one-sided derivatives, so with $h' = ch$,
\[
  \gamma^2_h(u) := \bigl\|\bar\psi_d(h) - \bar\psi_{d'}(h')\bigr\|^2_{\mathcal{H}_k}
  = h^2 B^2 + O(h^3),
  \qquad
  B = \|b_d - c\,b_{d'}\|_{\mathcal{H}_k},
\]
and $B > 0$ except in the nongeneric case $b_d = c\,b_{d'}$.

For the stochastic part, write
\[
  \hat\gamma^2_{k,\mathrm{std}}(u) - \gamma^2_h(u) = L_n + Q_n ,
\]
where $L_n$ collects the first-order projections of the Hoeffding
decomposition and $Q_n$ collects its degenerate part and the terms from
the ratio form. The decomposition is written out in the proof of
Lemma~\ref{lemmanull}, and applies here because the standard statistic
differs from ours only in its weights. There, $L_n$ is negligible under
$H_0$ because it is linear in $\bar\psi_d(h) - \bar\psi_{d'}(h')$, which
is $O(h^{\nu+1})$ with our weights. With a symmetric kernel at a boundary,
this difference is instead $O(h)$, so $L_n = O_p(h\,t_n^{-1/2})$. The
bound $Q_n = O_p(t_n^{-1})$ does not use the moments of the weights and
still holds. Multiplying by $t_n$, under $H_0$,
\[
  t_n\,\hat\gamma^2_{k,\mathrm{std}}(u)
  = t_n h^2 B^2\,(1 + o(1)) + O_p\bigl((t_n h^2)^{1/2}\bigr) + O_p(1).
\]
If $t_n h^2 \to \infty$ (standard condition on the bandwidth sequence), the first term diverges and dominates the other
two. Hence $t_n\,\hat\gamma^2_{k,\mathrm{std}}(u) \to \infty$
in probability, while the critical value converges to the finite
quantile $c_{1-\alpha}(u)$, so the test rejects $H_0$ with probability
tending to one.

Our approach takes the weights of Assumption~\ref{Ass:bk}, then the moments of orders
$1, \dots, \nu$ vanish on the half-line, so $b_d = 0$ and the bias is
of order $h^{\nu+1}$, as shown in the proof of Lemma~\ref{lemmaconsistency};
the undersmoothing condition of Assumption~\ref{Ass4} then makes it
negligible.
\end{proof}

\phantomsection
\label{prooflema1}
\begin{proof}[Proof of Lemma~\ref{lemmaconsistency}]

\textit{Case 1: $l\neq l'$ and $d=d'$.}
Define the generalized U-statistic \citep{Lee1990}
\[
V_n(u)
=
\binom{n_{ld}}{2}^{-1}
\binom{n_{l'd'}}{2}^{-1}
\sum_{i_1<i_2}\sum_{j_1<j_2}
\eta\bigl(W_{i_1}^{(l)}, W_{i_2}^{(l)}; W_{j_1}^{(l')}, W_{j_2}^{(l')}\bigr),
\]
where the sums run over $i_1,i_2\in l^{(d)}$ and
$j_1,j_2\in l'^{(d')}$, and
\[
\eta\bigl(W_{i_1}^{(l)}, W_{i_2}^{(l)}; W_{j_1}^{(l')}, W_{j_2}^{(l')}\bigr)
=
\Bigl[
k(Y_{i_1}^{(l)}, Y_{i_2}^{(l)})
+ k(Y_{j_1}^{(l')}, Y_{j_2}^{(l')})
\]
\[
- \tfrac{1}{2}\bigl\{
k(Y_{i_1}^{(l)}, Y_{j_1}^{(l')})
+ k(Y_{i_2}^{(l)}, Y_{j_2}^{(l')})
+ k(Y_{i_1}^{(l)}, Y_{j_2}^{(l')})
+ k(Y_{i_2}^{(l)}, Y_{j_1}^{(l')})
\bigr\}
- \gamma^2_k(u)
\Bigr]
\,G_{i_1}G_{i_2}G'_{j_1}G'_{j_2}.
\]
Let
$F := \{n_{ld}(n_{ld}-1)\}^{-1}\sum_{i_1\neq i_2} G_{i_1}G_{i_2}$ and
$F' := \{n_{l'd'}(n_{l'd'}-1)\}^{-1}\sum_{j_1\neq j_2} G'_{j_1}G'_{j_2}$.
The within-group terms of $\hat\gamma^2_k(u)$ are reproduced exactly by
$V_n(u)/(FF')$, and the cross term differs only through the diagonal
pairs $i_1 = i_2$ and $j_1 = j_2$ in its normalization, so that
\[
\hat{\gamma}^2_k(u) - \gamma^2_k(u)
=
\frac{V_n(u)}{F\,F'} + o_p\bigl(t_n^{-1}\bigr).
\]
By Assumptions~\ref{Ass3}, \ref{Ass:bk} and~\ref{Ass5},
$F \xrightarrow{p} \bar f^{\,2}$ and $F' \xrightarrow{p} \bar f'^{\,2}$,
both strictly positive. It therefore suffices to show
\begin{equation}\label{eq:B1}
\mathbb{E}\bigl(V_n(u)\bigr) = o(1),
\qquad
\mathrm{var}\bigl(V_n(u)\bigr) = o(1).
\end{equation}

\textit{Starting with the first part of \ref{eq:B1}.}
The argument follows the proof of Theorem~2 in
\citet{yan2025distancekernelbasedmeasuresglobal} with three
modifications: (i) the marginal density of the covariates is replaced
by the subgroup density $f^{(l)}_{U\mid D=d}$, whose limit at $u$ is
$\bar f > 0$ by Assumption~\ref{Ass5}; (ii) the Taylor expansion is
applied within $N^{(l)}_d(u)$ to the regime-specific embedding
$\psi^{(l)}_d$, whose $\nu+1$-fold differentiability up to $u$ is
guaranteed by Assumption~\ref{Ass6}; and (iii) the product kernel is
$K_{u,d}$ of \eqref{eq:boundary_weights}, whose moments vanish up to
order $\nu$ by Assumption~\ref{Ass3} in the $X$ directions and by
Assumption~\ref{Ass:bk} in the $Z$ direction.

Consider the cross term. By independence between $i, i' \in l^{(d)}$
and $j, j' \in l'^{(d')}$ and the change of variables
$t=h^{-1}(U_i^{(l)}-u)$, $r=h^{-1}(U_{i'}^{(l)}-u)$,
$v=h'^{-1}(U_j^{(l')}-u)$, $w=h'^{-1}(U_{j'}^{(l')}-u)$,
\[
\mathbb{E}\bigl[
k(Y_i^{(l)}, Y_j^{(l')})\,
G_i G_{i'} G'_j G'_{j'}
\bigr]
=\int
\bigl\langle
\psi^{(l)}_d(u+ht),\, \psi^{(l')}_{d'}(u+h'v)
\bigr\rangle_{\mathcal{H}_k}
K_{u,d}(t)K_{u,d}(r)K_{u,d'}(v)K_{u,d'}(w)
\]
\[
\times\;
f^{(l)}_{U\mid D=d}(u+ht)\,
f^{(l)}_{U\mid D=d}(u+hr)\,
f^{(l')}_{U\mid D=d'}(u+h'v)\,
f^{(l')}_{U\mid D=d'}(u+h'w)\,
dt\,dr\,dv\,dw.
\]
A Taylor expansion of order $\nu+1$ around $u$ within
$N^{(l)}_d(u)$ and $N^{(l')}_{d'}(u)$, together with the moment
conditions in (iii), gives
\[
=
m^{(l,l')}_{dd'}(u)\,\bar f^{\,2}\,\bar f'^{\,2}
+ O\bigl(h^{\nu+1}+h'^{\nu+1}\bigr).
\]
The within-group terms and the normalizing expectation are handled
identically. After combining all four terms, the leading parts cancel
by definition of $\gamma^2_k(u)$, yielding
\[
\mathbb{E}\bigl(V_n(u)\bigr)
= O\bigl(h^{\nu+1}+h'^{\nu+1}\bigr) = o(1)
\]
by Assumption~\ref{Ass4}.

\textit{Now the second part of \ref{eq:B1}.}
Following \citet{Lee1990}, the variance of the two-sample U-statistic can be written as
\[
\mathrm{var}\bigl(V_n(u)\bigr)
=
\sum_{c=0}^{2}\sum_{s=0}^{2}
\binom{2}{c}\binom{2}{s}
\binom{n_{ld}-2}{2-c}^{-1}\!
\binom{n_{l'd'}-2}{2-s}^{-1}
\sigma^2_{c,s},
\]
where $\sigma^2_{c,s}$ is the variance of the projection of $\eta$ onto
$c$ observations from $l^{(d)}$ and $s$ observations from
$l'^{(d')}$. A change of variables identical to the one above gives
$\sigma^2_{1,0}=O(h^{-q})$, $\sigma^2_{0,1}=O(h'^{-q'})$,
$\sigma^2_{1,1}=O(h^{-q}h'^{-q'})$, $\sigma^2_{2,0}=O(h^{-2q})$,
$\sigma^2_{0,2}=O(h'^{-2q'})$, and
$\sigma^2_{2,2}=O(h^{-2q}h'^{-2q'})$, with the remaining terms bounded
analogously. Therefore,
\[
\mathrm{var}\bigl(V_n(u)\bigr)
=
O\!\left(
\frac{1}{n_{ld}h^{q}}
+
\frac{1}{n_{l'd'}h'^{q'}}
\right)
= o(1)
\]
by Assumption~\ref{Ass4}. This establishes~\eqref{eq:B1} for
Case~1.

\textit{Case 2: $l=l'$ and $d\neq d'$.} Within population $l$, the groups
$l^{(d)}$ and $l^{(d')}$ are disjoint, and, conditional on the regime
indicators, their observations are independent. The within-group terms
of $\hat{\gamma}^2_k(u)$ involve only observations within $l^{(d)}$ and
$l^{(d')}$, respectively, and their convergence follows from Case~1
applied to each subgroup. For the cross term, since $i\in l^{(d)}$ and
$j\in l^{(d')}$ are distinct observations, the conditional joint
density factorizes as
\[
f(y_i,u_i,y_j,u_j)
=
f^{(l)}_{Y,U\mid D=d}(y_i,u_i)\,
f^{(l)}_{Y,U\mid D=d'}(y_j,u_j),
\]
so that the cross-group kernel expectation equals
$\langle \psi^{(l)}_d(v), \psi^{(l)}_{d'}(v')\rangle_{\mathcal{H}_k}$,
which is $(\nu+1)$-times continuously differentiable in $(v,v')$ on
$N^{(l)}_d(u) \times N^{(l)}_{d'}(u)$ by Assumption~\ref{Ass6}. The
Taylor expansion and change of variables then proceed exactly as in
Case~1, and $\hat{\gamma}^2_k(u) \xrightarrow{p}\gamma^2_k(u)$ follows.
\end{proof}

\phantomsection
\label{prooflema3}
\begin{proof}[Proof of Lemma~\ref{lemmanull}]

\textit{Case 1: $l\neq l'$ and $d=d'$.}
Recall from the proof of Lemma~\ref{lemmaconsistency} that
\[
\hat{\gamma}^2_{k}(u)
=
\bigl(\bar f^{\,2}\,\bar f'^{\,2} + o_p(1)\bigr)^{-1}
V_n(u) + o_p\bigl(t_n^{-1}\bigr),
\]
and write the Hoeffding decomposition of $V_n(u)$ as
\[
V_n(u)
=
\mathbb{E}\bigl(V_n(u)\bigr)
+ 2H^{(1,0)} + 2H^{(0,1)}
+ H^{(2,0)} + 4H^{(1,1)} + H^{(0,2)}
+ R_n,
\]
where $H^{(1,0)} = n_{ld}^{-1}\sum_{i\in l^{(d)}}\eta^{(1,0)}(W_i^{(l)})$
and $H^{(0,1)} = n_{l'd'}^{-1}\sum_{j\in l'^{(d')}}\eta^{(0,1)}(W_j^{(l')})$
are the first-order projections, $H^{(2,0)}$, $H^{(1,1)}$ and
$H^{(0,2)}$ the second-order projections, and $R_n$ collects the
higher-order terms \citep{Lee1990}.

\textit{Negligibility of the first-order projections under $H_0$.}
Under $H_0$, $P^{(l)}_{Y\mid U=u,D=d}=P^{(l')}_{Y\mid U=u,D=d'}$, with
common conditional density $f(\cdot\mid u)$. The first-order
projection collects, for each observation, the within-group and
cross-group contributions of $\eta$. Their leading terms are
$G_i\langle\phi(Y_i^{(l)}), \psi^{(l)}_d(u)\rangle_{\mathcal{H}_k}$
and $G_i\langle\phi(Y_i^{(l)}), \psi^{(l')}_{d'}(u)\rangle_{\mathcal{H}_k}$,
which cancel under $H_0$. By the calculations of
Lemma~\ref{lemmaconsistency}, what remains is driven by the bias:
\[
\eta^{(1,0)}(W_i^{(l)})
=
G_i
\Bigl\{
\int k(Y_i^{(l)},y)\,f(y\mid u)\,dy + 1
\Bigr\}
\times O\bigl(h^{\nu+1}+h'^{\nu+1}\bigr)
+ O\bigl(h^{\nu+1}+h'^{\nu+1}\bigr),
\]
so that
\[
\mathrm{Var}\bigl\{\eta^{(1,0)}(W_i^{(l)})\bigr\}
= O\bigl(h^{-q}\,(h^{2{(\nu+1)}}+h'^{2{(\nu+1)}})\bigr),
\]
and analogously for $\eta^{(0,1)}$. Hence
$H^{(1,0)} = O_p\bigl(t_n^{-1/2}(h^{\nu+1} + h'^{\nu+1})\bigr)$, and, under the
undersmoothing condition in Assumption~\ref{Ass4},
$2H^{(1,0)}+2H^{(0,1)}=o_p(t_n^{-1})$. The asymptotic distribution of
$t_n V_n(u)$ is therefore determined by the second-order projections.

\textit{Spectral decomposition and limiting distribution.}
The argument now follows the proof of Theorem~3 in
\citet{yan2025distancekernelbasedmeasuresglobal}, with the marginal
density replaced by the subgroup density and the unconditional
distribution replaced by $P^{(l)}_{Y\mid U=u,D=d}$. Define the
double-centered kernel
\[
\widetilde{k}(y,y')
=
k(y,y')
- \mathbb{E}\bigl[k(y,Y')\bigr]
- \mathbb{E}\bigl[k(Y,y')\bigr]
+ \mathbb{E}\bigl[k(Y,Y')\bigr],
\qquad
Y,Y'\overset{i.i.d.}{\sim}P^{(l)}_{Y\mid U=u,D=d}.
\]
Under $H_0$, this kernel is the same for both groups and admits the
spectral decomposition
\[
\widetilde{k}(y,y')
= \sum_{r=1}^\infty \lambda_r\,\varphi_r(y)\,\varphi_r(y'),
\]
where $\{\lambda_r\}$ are the eigenvalues and $\{\varphi_r\}$ the
orthonormal eigenfunctions of $\widetilde{k}$ with respect to
$P^{(l)}_{Y\mid U=u,D=d}$. Let $\sigma_1^2 := \kappa/\bar f$ and
$\sigma_2^2 := \kappa'/\bar f'$. By the Lyapunov CLT applied within
each subgroup,
\[
\bigl(\bar f\,\bar f'\bigr)^{-2}
\,t_n\,
\bigl(H^{(2,0)}+4H^{(1,1)}+H^{(0,2)}\bigr)
\xrightarrow{d}
\sum_{r=1}^\infty \lambda_r
\left\{
\left(
\frac{\zeta_r}{\sqrt{\rho}}
- \frac{\eta_r}{\sqrt{1-\rho}}
\right)^2
- \frac{(1-\rho)\sigma_1^2+\rho\,\sigma_2^2}{\rho(1-\rho)}
\right\},
\]
where $\{\zeta_r\}$ and $\{\eta_r\}$ are independent sequences with
$\zeta_r \overset{i.i.d.}{\sim}\mathcal{N}(0,\sigma_1^2)$ and
$\eta_r \overset{i.i.d.}{\sim}\mathcal{N}(0,\sigma_2^2)$. Since
$\zeta_r/\sqrt{\rho} - \eta_r/\sqrt{1-\rho}$ is normal with variance
$s^2 := \sigma_1^2/\rho + \sigma_2^2/(1-\rho)$, the limit can be written
as $s^2\sum_{r\ge1}\lambda_r(\xi_r^2-1)$ with $\{\xi_r\}$ independent
standard normal variables, which is the form of $W_u$ in
Lemma~\ref{lemmanull}.

The higher-order terms satisfy $t_n^2\,\mathrm{Var}(R_n)=o(1)$. For the
centring term, the proof of Proposition~\ref{prop:bias}
shows that under $H_0$ the bias is $O(h^{2(\nu+1)}+h'^{2(\nu+1)})$, so that
$t_n\,\mathbb{E}\bigl(V_n(u)\bigr) = O\bigl(t_n(h^{2(\nu+1)}+h'^{2(\nu+1)})\bigr)
= o(1)$ by Assumption~\ref{Ass4}. The conclusion
$t_n\,\hat{\gamma}^2_k(u) \xrightarrow{d} W_u$ follows.

\textit{Case 2: $l=l'$ and $d\neq d'$.}
The groups $l^{(d)}$ and $l^{(d')}$ are disjoint and, conditional on
the regime indicators, independent. Under $H_0$, the common conditional
distribution is
$P^{(l)}_{Y\mid U=u,D=d}=P^{(l)}_{Y\mid U=u,D=d'}=:P(\cdot\mid u)$, so
the double-centred kernel $\widetilde{k}$ is defined with respect to
$P(\cdot\mid u)$ and the spectral decomposition proceeds identically to
Case~1, with $\bar f = \bar f^{(l)}_d(u)$ and
$\bar f' = \bar f^{(l)}_{d'}(u)$. The differentiability of
$(v,v') \mapsto \langle\psi^{(l)}_d(v), \psi^{(l)}_{d'}(v')\rangle_{\mathcal{H}_k}$
on $N^{(l)}_d(u) \times N^{(l)}_{d'}(u)$, implied by
Assumption~\ref{Ass6}, justifies the Taylor expansion used in the
negligibility argument. The limiting distribution takes the same form
as in Case~1.
\end{proof}

\phantomsection
\label{prooflema2}
\begin{proof}[Proof of Lemma~\ref{lemmanormal_alt}]

\textit{Case 1: $l\neq l'$ and $d=d'$.}
Recall from the proof of Lemma~\ref{lemmaconsistency} that
\[
\hat{\gamma}^2_{k}(u) - \gamma^2_{k}(u)
=
\bigl(\bar f^{\,2}\,\bar f'^{\,2} + o_p(1)\bigr)^{-1}
V_n(u) + o_p\bigl(t_n^{-1}\bigr).
\]
It therefore suffices to establish the asymptotic distribution of
$V_n(u)$, whose Hoeffding decomposition is
\[
V_n(u)
=
\mathbb{E}\bigl(V_n(u)\bigr)
+ 2H^{(1,0)}
+ 2H^{(0,1)}
+ R_n,
\]
where $H^{(1,0)}$ and $H^{(0,1)}$ are the first-order projections
defined in the proof of Lemma~\ref{lemmanull} and $R_n$ collects all
higher-order terms. Under the fixed alternative $\gamma^2_k(u)>0$, the
U-statistic is non-degenerate, and the first-order projections dominate.
Their variances satisfy
\[
\mathrm{Var}\bigl\{\eta^{(1,0)}(W_i^{(l)})\bigr\}
= \xi_{1}^2
= \sigma_{1,0}^2\,h^{-q},
\qquad
\mathrm{Var}\bigl\{\eta^{(0,1)}(W_j^{(l')})\bigr\}
= \xi_{2}^2
= \sigma_{0,1}^2\,h'^{-q'},
\]
so that
$\mathrm{Var}(H^{(1,0)}) = \xi_1^2/n_{ld}$ and
$\mathrm{Var}(H^{(0,1)}) = \xi_2^2/n_{l'd'}$. Under the stated moment
conditions, the Lyapunov CLT yields
\[
\frac{H^{(1,0)} + H^{(0,1)}}
{\sqrt{\xi_1^2/n_{ld} + \xi_2^2/n_{l'd'}}}
\xrightarrow{d} \mathcal{N}(0,1).
\]
The higher-order terms are degenerate, so
$\mathrm{Var}(R_n) = O(t_n^{-2})$, while
$\xi_1^2/n_{ld} + \xi_2^2/n_{l'd'} \asymp t_n^{-1}$. Moreover,
$\mathbb{E}(V_n(u)) = O(h^{\nu+1} + h'^{\nu+1})$ by the proof of
Lemma~\ref{lemmaconsistency}. Hence, under the undersmoothing condition
$t_n^{1/2}(h^{\nu+1}+h'^{\nu+1})\to 0$ implied by Assumption~\ref{Ass4},
\[
\frac{R_n}
{\sqrt{\xi_1^2/n_{ld}+\xi_2^2/n_{l'd'}}}
= o_p(1),
\qquad
\frac{\mathbb{E}\bigl(V_n(u)\bigr)}
{\sqrt{\xi_1^2/n_{ld}+\xi_2^2/n_{l'd'}}}
= o(1),
\]
and therefore
\[
\frac{V_n(u)}
{\sqrt{\xi_1^2/n_{ld}+\xi_2^2/n_{l'd'}}}
\xrightarrow{d} \mathcal{N}(0,4).
\]
Since
\[
t_n\Bigl(\frac{\xi_1^2}{n_{ld}}+\frac{\xi_2^2}{n_{l'd'}}\Bigr)
=
\frac{t_n\,\sigma_{1,0}^2}{n_{ld}h^{q}}
+
\frac{t_n\,\sigma_{0,1}^2}{n_{l'd'}h'^{q'}}
\to
\frac{\sigma_{1,0}^2}{\rho}+\frac{\sigma_{0,1}^2}{1-\rho},
\]
we obtain
\[
\sqrt{t_n}\,\bigl(\hat{\gamma}^2_{k}(u)-\gamma^2_{k}(u)\bigr)
\xrightarrow{d}
\mathcal{N}\bigl(0,\,\sigma^2_{u}\bigr),
\qquad
\sigma^2_{u}
=
\frac{4}{\bar f^{\,4}\,\bar f'^{\,4}}
\left(\frac{\sigma_{1,0}^2}{\rho}+\frac{\sigma_{0,1}^2}{1-\rho}\right).
\]

\textit{Case 2: $l=l'$ and $d\neq d'$.}
The groups $l^{(d)}$ and $l^{(d')}$ are disjoint and, conditional on
the regime indicators, independent. The Hoeffding decomposition and
the CLT argument proceed exactly as in Case~1, with
$\bar f = \bar f^{(l)}_d(u)$ and $\bar f' = \bar f^{(l)}_{d'}(u)$. The
projection $\eta^{(1,0)}$ involves the cross-group kernel expectation
$\langle \psi^{(l)}_d(v), \psi^{(l)}_{d'}(v')\rangle_{\mathcal{H}_k}$,
whose differentiability on $N^{(l)}_d(u) \times N^{(l)}_{d'}(u)$,
one-sided at boundary points, follows from Assumption~\ref{Ass6} and
justifies the Taylor expansion used in the variance calculations. The
conclusion is the same as in Case~1.
\end{proof}

\phantomsection

\label{proofsize}
\begin{proof}[Proof of Corollary~\ref{lemmasize}]
Under $H_0$, Lemma~\ref{lemmanull} gives
$t_n\,\hat\gamma^2_k(u) \xrightarrow{d} W_u$, and by
Assumption, $\hat c_{1-\alpha}(u) \xrightarrow{p}
c_{1-\alpha}(u)$. By Slutsky's lemma,
\[
  t_n\,\hat\gamma^2_k(u) - \hat c_{1-\alpha}(u)
  \xrightarrow{d} W_u - c_{1-\alpha}(u).
\]
Since $W_u = \sum_r \lambda_r(\xi_r^2 - 1)$ with at least one
$\lambda_r > 0$, its distribution is continuous, so $0$ is a continuity
point of the distribution of $W_u - c_{1-\alpha}(u)$. Hence
\[
  \mathbb{P}\bigl(t_n\,\hat\gamma^2_k(u) > \hat c_{1-\alpha}(u)\bigr)
  \to \mathbb{P}\bigl(W_u > c_{1-\alpha}(u)\bigr) = \alpha,
\]
where the last equality holds by definition of $c_{1-\alpha}(u)$.
\end{proof}
\phantomsection
\label{proofpower}
\begin{proof}[Proof of Theorem~\ref{thm:power}]
We follow the steps of the consistency argument in
\citet{JMLR:v13:gretton12a}: we write the statistic as its population
value plus terms of smaller order, and compare it with the critical
value. Unlike the fixed-alternative case, we only need the order of
each term, not a limiting distribution. Since the assumptions hold
uniformly along the sequence, all bounds below hold with constants that
do not depend on $n$. We give the argument for Case~1 ($l=l',d \neq d'$), Case~2 ($l\neq l',d = d'$) is
identical.

For each regime, let $\hat\psi_d(u) := \sum_i w_i\,k(Y_i, \cdot)$ denote
the normalized weighted average of the feature maps that enters
\eqref{eq:cmmd_estimator}, and let $\bar\psi_d(h)$ be its centre, as
defined in the proof of Lemma~\ref{lemmaconsistency}. Adding and
subtracting $\bar\psi_d(h)$,
\[
  \hat\psi_d(u) = \psi_d(u) + b_d + e_d,
  \qquad
  b_d := \bar\psi_d(h) - \psi_d(u),
  \quad
  e_d := \hat\psi_d(u) - \bar\psi_d(h),
\]
where the bias $b_d$ is deterministic and $b_d = O(h^{\nu+1})$ by the bias
order established in that proof, and $e_d$ is the sampling error. The
estimator \eqref{eq:cmmd_estimator} equals
$\|\hat\psi_d(u) - \hat\psi_{d'}(u)\|^2_{\mathcal{H}_k}$ minus the
diagonal terms $i = j$ of the within-regime sums, which are of order
$O_p(t_n^{-1})$. To see this, note that $k(y,y) \le \bar k := \sup_y k(y,y)$, so the
diagonal of the regime-$d$ term satisfies
\[
  \sum_i w_i^2\,k(Y_i,Y_i) \le \bar k \sum_i w_i^2,
  \qquad
  \sum_i w_i^2 = \frac{\sum_i G_{d,i}^2}{\bigl(\sum_i G_{d,i}\bigr)^2}.
\]
By the proof of Lemma~\ref{lemmaconsistency},
$\sum_i G_{d,i}^2 = O_p(n_{ld}\,h^{-q})$ and
$n_{ld}^{-1}\sum_i G_{d,i} \xrightarrow{p} \bar f > 0$, so
$\sum_i w_i^2 = O_p\bigl((n_{ld}h^{q})^{-1}\bigr) = O_p(t_n^{-1})$. Hence, with
$B := b_d - b_{d'}$ and $E := e_d - e_{d'}$,
\[
  \hat\gamma^2_k(u) = \|\Delta_n + B + E\|^2_{\mathcal{H}_k} + O_p(t_n^{-1}).
\]

The bias terms satisfy
$2\langle \Delta_n, B\rangle = O\bigl(\delta_n(h^{\nu+1} + h'^{\nu+1})\bigr)$ and
$\|B\|^2 = O(h^{2({\nu+1})} + h'^{2({\nu+1})})$. For the first-order term, the
variance bounds in the proof of Lemma~\ref{lemmanull} give
$\mathrm{Var}\langle a, E\rangle = O(\|a\|^2_{\mathcal{H}_k}\,t_n^{-1})$
for any fixed $a \in \mathcal{H}_k$, since each observation contributes a
term of variance $O(h^{-q})$ and $E$ averages over $n$ observations.
With $a = \Delta_n + B$,
\[
  2\langle \Delta_n + B, E\rangle
  = O_p\bigl(t_n^{-1/2}(\delta_n + h^{\nu+1} + h'^{\nu+1})\bigr).
\]
Under $H_0$, $\Delta_n = 0$ and this term is negligible, which is why
the degenerate part drives the null limit. Under the local alternative
it is linear in $\Delta_n$ and does not vanish. Finally, $\|E\|^2 = O_p(t_n^{-1})$.

Multiplying by $t_n$,
\[
  t_n\,\hat\gamma^2_k(u)
  = t_n\delta_n^2
  + O\bigl(t_n\delta_n(h^{\nu+1} + h'^{\nu+1})\bigr)
  + O\bigl(t_n(h^{2({\nu+1})} + h'^{2({\nu+1})})\bigr)
  + O_p\bigl(t_n^{1/2}(\delta_n + h^{\nu+1} + h'^{\nu+1})\bigr)
  + O_p(1).
\]
Divide by $t_n\delta_n^2$, and use $t_n(h^{2{(\nu+1)}} + h'^{2{(\nu+1)}}) \to 0$
(Assumption~\ref{Ass4}) and $t_n\delta_n^2 \to \infty$. Writing
$r_n := t_n(h^{2{(\nu+1)}} + h'^{2{(\nu+1)}})$ and $s_n := t_n\delta_n^2$, the
ratios are
\[
  \frac{h^{\nu+1} + h'^{\nu+1}}{\delta_n} \lesssim \Bigl(\frac{r_n}{s_n}\Bigr)^{1/2},
  \qquad
  \frac{r_n}{s_n},
  \qquad
  s_n^{-1/2},
  \qquad
  \frac{r_n^{1/2}}{s_n},
  \qquad
  \frac{O_p(1)}{s_n},
\]
all of which tend to zero, since $r_n \to 0$ and $s_n \to \infty$.
Therefore
$t_n\,\hat\gamma^2_k(u) / (t_n\delta_n^2) \xrightarrow{p} 1$, and
$t_n\,\hat\gamma^2_k(u) \xrightarrow{p} \infty$.

By Assumption, $\hat c_{1-\alpha}(u) = O_p(1)$, the critical
value of $\hat\gamma^2_k(u)$ is of order $t_n^{-1}$, as the threshold in \citet{JMLR:v13:gretton12a}. Hence
\[
P_n\big(t_n\hat\gamma^2_k(u) > \hat c_{1-\alpha}(u)\big) \to 1
\]
\end{proof}

\end{appendices}
\end{document}